\documentclass[]{aastex631}
\usepackage{amssymb}
\usepackage{amsmath}
\usepackage{appendix}
\usepackage{mathrsfs}

\newcommand{\ergs}{\text{~erg}\text{~s}^{-1}}
\newcommand{\cm}{\text{~cm}}
\newcommand{\s}{\text{~s}}



\shortauthors{Chen $\&$ Dai}
\shorttitle{ZEBRA in AGN disk}

\begin{document}
	
	\title{Low Angular Momentum Envelope Accretion of Black Holes in Accretion Disks of Active Galactic Nuclei}
	
	\author[0000-0001-8955-0452]{Ken Chen}
	
	\author[0000-0002-7835-8585]{Zi-Gao Dai}
	
	\affiliation{Department of Astronomy, School of Physical Sciences, 
		University of Science and Technology of China, Hefei 230026, People’s Republic of China; cken@ustc.edu.cn, daizg@ustc.edu.cn}

\begin{abstract}
Active galactic nucleus (AGN) disks fuel embedded 
stellar-mass black holes (sBHs) at hyper-Eddington 
rates; yet the actual mass growth of these objects 
remains highly uncertain. In this paper, we
investigate low-angular-momentum envelope accretion 
onto sBHs using the ZEro-BeRnoulli Accretion (ZEBRA) 
formalism and develop a coevolution 
framework for the sBH and its envelope, 
revealing three distinct phases: 
a brief hyper-Eddington growth burst, 
a self-regulated plateau, and a later cyclic 
state. This evolutionary path substantially 
suppresses the time-averaged accretion rate. 
We further demonstrate that the accretion flow 
towards the sBH embedded in an AGN disk bifurcates 
into envelope and disk modes depending on the 
density and specific angular momentum of the 
captured ambient gas. Both modes typically 
yield modest sBH mass growth; yet in 
favorable environments, envelope 
accretion can drive sBHs to 
intermediate-mass black hole masses. 
Jets launched during the early hyper-Eddington 
phase may produce detectable transients, 
establishing the envelope as a key player 
in both the growth and observability of 
sBHs in AGN disks.
\end{abstract}
\keywords{Accretion (14); Black holes (162); Active galactic nuclei (16)}

\section{Introduction}
The accretion disk of an active galactic nucleus (AGN) 
provides an extreme gaseous environment for 
stellar-mass black holes(sBHs), where the gas drives
their capture \citep[e.g.,][]{Fabj20,Rowan251}, 
migration \citep[e.g.,][]{Secunda19,Grishin24}, 
binary formation \citep[e.g.,][]{Whitehead24,Rowan252}, 
binary hardening \citep[e.g.,][]{LiYP21,Vaccaro24}, 
and eventual mergers 
\citep[e.g.,][]{Tagawa20,McKernan25,Tagawa262,Vaccaro26}. 
Beyond these dynamical processes, gas accretion
onto sBHs alters their masses \citep{Rozner26} and 
spins \citep{Bartos26}—potentially explaining
the observed high-spin binary black hole (BBH)
merger subpopulation \citep{Li26,GWTC5}—and can 
power electromagnetic counterparts to BBH mergers
\citep[e.g.,][]{Tagawa23,ChenK24,Rodriguez-Ramirez24},
enabling multimessenger observations of AGN
disk events \citep[e.g.,][]{Graham20,Graham23,Cabrera24,He26}.

Despite its importance, the actual accretion processes 
of sBHs in AGN disks remain highly uncertain. 
While the mass capture rate typically reaches 
hyper-Eddington values, the fraction that 
eventually accretes onto the sBH is debated 
across orders of magnitude. Adopting the 
inflow–outflow solution 
\citep{Begelman12}, various
works have constructed disk-mode accretion models 
\citep{Pan21,Wang21,Tagawa22,ChenK23}. Recent 3D 
hydrodynamical simulations, however, suggest that 
the gas around an embedded sBH forms a 
quasi-spherical envelope
\citep[e.g.,][]{Kaaz231,Whitehead25}, pointing to
envelope-mode accretion as a viable alternative.

Envelope accretion has been invoked in 
various astrophysical contexts, including 
jetted super-Eddington tidal disruption events 
\citep{Coughlin14,Eyles-Ferris22,Metzger22},
rapid growth of seed black holes in the early 
Universe \citep{Inayoshi16,Begelman17,Coughlin24}
and the recently identified little red dots
\citep{Kido25,Begelman26}. In all these scenarios, 
the specific angular momentum of the infalling 
gas is sufficiently low that circularization 
is incomplete, driving the formation of a 
quasi-spherical envelope—with accretion rates 
greatly exceeding Eddington—rather than a 
disk. Despite these broad applications, 
however, the structure and long-term 
evolution of such envelopes around sBHs 
embedded in AGN disks remain largely 
unexplored, with only limited recent 
work addressing this regime 
\citep{Tagawa261,Tagawa262}.

In this paper, we construct a model for 
low-angular-momentum circum-sBH accretion 
envelopes and develop a time-dependent 
framework to track the coupled evolution 
of the sBH and its envelope. Applying this 
model in combination with our previous 
disk accretion model presented in 
\cite{ChenK23}, we focus on the mass 
growth of sBHs embedded in AGN disks.
The paper is organized as follows. In Section 
\ref{Sec2}, we describe the accretion mode 
transition in AGN disks and present the 
governing equations for the circum-sBH-envelope 
structure and evolution. Section \ref{Sec3} shows 
the evolutionary dynamics of the sBH-envelope 
system, covering the early hyper-Eddington phase, 
the self-regulated evolution, and the effects of 
gravitational instability (GI). In Section \ref{Sec4}, 
we apply our model to study the evolution of sBHs, 
including mass growth and radial migration, across 
the AGN disk parameter space, and we discuss the 
formation of intermediate-mass black holes (IMBHs) 
and the jet and EM signatures 
resulting from sBH accretion.
We summarize our conclusions and discuss the 
limitations of our model in Section 
\ref{Sec5}. $c$ and $G$ are the speed of light and 
the gravitational constant, respectively.

\section{Zero-Bernoulli Accretion in AGN disks}
\label{Sec2}
\subsection{Accretion Modes onto an AGN Disk-embedded sBH}
The AGN accretion disk is an extreme environment characterized by a dense 
gas distributed over an extended vertical scale height \citep{Netzer13}.
A stellar-mass black hole embedded in such a disk can capture
surrounding gas and trigger its accretion process, with the mass capture
rate estimated as a modified Bondi–Holye–Lyttleton (BHL)
formalism \citep{Kocsis11, Pan21}
\begin{equation}
\dot{M}_{\rm {cap}}=\dot{M}_{\rm{BHL}} \times \min \left\{1, \frac{H}{r_{\rm{BHL}}}\right\} \times \min \left\{1, \frac{r_{\rm {Hill }}}{r_{\mathrm{BHL}}}\right\},
\end{equation}
where \citep{Edgar04}
\begin{equation}
\dot{M}_{\rm{BHL}}=\frac{4 \pi G^2 m^2 \tilde{\rho}}{(v_{\rm{rel}}^{2}+{c}_{s}^{2} )^{3/2}}.
\end{equation}
Here, $\tilde{\rho}$, $H$ and ${c}_{s}$ 
denote the density, scale height, and 
local sound speed of the AGN disk, respectively.
\(v_{\rm{rel}}\) is the relative velocity between 
the sBH and its surrounding gas, which includes
contribution from the relative bulk motion of the gas and
differential rotation of the disk \citep{Kocsis11}. 
For an sBH with mass $m$, its gravity-dominated 
radius is simplified as the minimum of its BHL radius,
$r_{\rm{BHL}}=G m/(v_{\rm{rel}}^{2}+{c}_{s}^{2})$, and its Hill radius,
$r_{\rm{Hill}}=(m/3M)^{1/3} R$, where $M$ is the mass of 
a central supermassive black hole (SMBH) and $R$ is the distance of 
the sBH from the SMBH,
i.e., $r_{\rm{rel}}=\min \{r_{\rm{BHL}}, r_{\rm{Hill}}\}$. Across a 
broad parameter space of AGN accretion disks, this capture rate
is extremely high, $\dot{M}_{\rm {cap}} \gg \dot{M}_{\rm {Edd}}$,
where $\dot{M}_{\rm {Edd}}= L_{\rm {Edd}}/c^2$ \citep{ChenK23}.  
Hyper-Eddington accretion can realize in spherical accretion flow:
energetic photons are trapped and advected inwards by the dense
inflow, thereby preventing radiative 
feedback from choking the accretion 
at large radii  \citep{Begelman79},
where the trapping radius is given by
\begin{equation}
r_{\rm{tr}}=\dot{m} r_{\rm{g}},
\end{equation}
where $\dot{m}=\dot{M}_{\rm {cap}}/\dot{M}_{\rm {Edd}}$ and 
$r_{\rm{g}}= G m / c^2$. 

For an sBH embedded in the disk 
midplane on a prograde Keplerian circular 
orbit, the captured gas possesses 
nonnegligible relative angular momentum,
primarily due to the shear motion of the 
ambient disk \citep{Kocsis11}. 
The relative velocity arising from differential
rotation at $r_{\rm{rel}}$, in the rest
frame of the SMBH, can be approximated by
\citep{ChenK23,Jiao25}
\begin{equation} 
v_{\rm{rel}}(r_{\rm{rel}} )=V_{\rm{K}}(R)-V_{\rm{K}}(R+r_{\rm{rel}} )\approx \frac{1}{2} r_{\rm{rel}}{\Omega}_{\rm K} ,
\end{equation}
where $V_{\rm{K}}=\sqrt{G M/R}$ and ${\Omega}_{\rm K}=\sqrt{G M/R^3}$.
Assuming conservation of specific angular 
momentum, the captured material will settle 
into a Keplerian orbit around the sBH at the
circularization radius\footnote{Here,
\(r_{\text{cir}}=r_{\text{Hill}}/12\)
for \(r_{\text{Hill}}<r_{\text{BHL}}\), and 
\(r_{\text{cir}}=r_{\text{BHL}}^4/(4q_0 R^3)\)
for \(r_{\text{Hill}}>r_{\text{BHL}}\), where 
\(q_0=m/M\) is the mass ratio between the sBH and 
the SMBH. In the latter case, adopting 
\(c_s = (H/R)V_{\rm{K}}\) yields 
\(r_{\text{BHL}}\sim Gm/c_s^2=(H/R)^{-2}q_0R\),
which gives
\(r_{\text{cir}}/r_{\text{Hill}}\propto 
(r_{\text{BHL}}/r_{\text{Hill}})^4\propto
(q_0/(H/R)^3)^{8/3}\). This is approximately
consistent with the power-law trend of 
\(\simeq (q_0/(H/R)^3)^{3}\) found in
numerical simulations of circumplanetary 
disks \citep{Sagynbayeva25}, 
reflecting the impact of gas pressure through
its dependence on the disk scale height.
We note that our simplified \(r_{\text{rel}}\)
neglects the effect of gas pressure where
\(r_{\text{Hill}}<r_{\text{BHL}}\), which may 
introduce inaccuracy.},
\begin{equation} \label{rcir}
\sqrt{G mr_{\rm{cir}}}=v_{\rm{rel}}(r_{\rm{rel}} ) r_{\rm{rel}}, 
\end{equation}
which marks the scale where the rotational
support of the infalling gas becomes dynamically
important. 

The interplay between the trapping radius and the
circularization radius governs the morphology of
the accretion flow and leads to a bimodal accretion
behavior \citep{Begelman17}.
When $r_{\rm{cir}}>r_{\rm{tr}}$, the infalling gas
can efficiently cool by radiating away the
gravitational binding energy. It thus
settles into a circum-sBH disk around 
$ r_{\rm{cir}}$. Within the disk, once 
the radius falls below $r_{\rm{tr}}$, photons 
become significantly trapped,
and the flow transitions to an 
inflow–outflow thick-disk state 
\citep{Begelman12,Kitaki21},
with the sBH accretion 
rate being hyper-Eddington \citep{Pan21,ChenK23}
or at least Eddington \citep{Fragile25}. 
Conversely, when $r_{\rm{cir}}<r_{\rm{tr}}$, 
the immense released energy during infall is
trapped within the flow, violently heating the 
couple of gas and radiation, thereby driving 
its adiabatic
inflation into a quasi-spherical envelope. 
The marginally bound ZEro-BeRnoulli Accretion
(ZEBRA) model with a global Bernoulli parameter 
approaching zero self-consistently characterizes
the envelope structure \citep{Coughlin14}.
As the circularization is uncompleted, the 
specific angular momentum of 
the ZEBRA envelope is low and sub-Keplerian.

\begin{figure*}
	\begin{center}
		\includegraphics[width=0.9\textwidth]{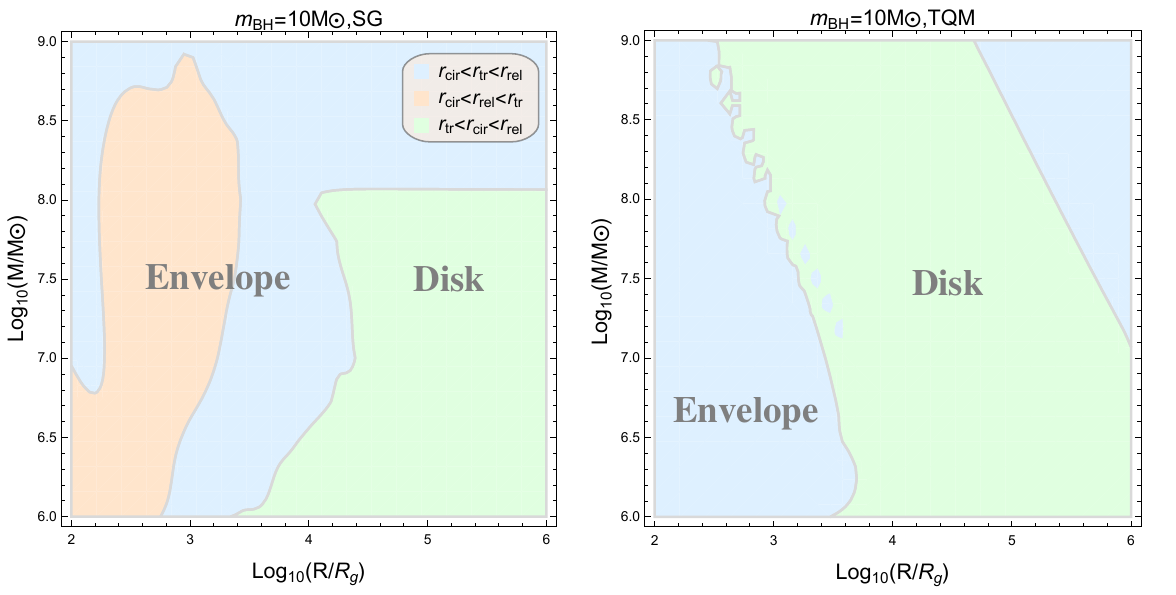}
	\end{center}
	\caption{Parameter-space classification of
        accretion modes for a stellar-mass black hole embedded in an AGN disk in the 
        $R\textendash M$ plane. Colored regions
        indicate the relative magnitudes of the
        photon-trapping radius $r_{\rm{tr}}$, the
		circularization radius $r_{\rm{cir}}$, and the sBH gravity-dominated 
		radius $r_{\rm{rel}}$. Green
	    regions mark where $r_{\rm{cir}}>r_{\rm{tr}}$,
        enabling disk-mode accretion onto the black hole; blue and red
        regions correspond to $r_{\rm{cir}}<r_{\rm{tr}}$, indicating
        envelope-mode accretion. Within this
        envelope regime, blue and red are
        further distinguished by the ordering of $r_{\rm{tr}}$ and $r_{\rm{rel}}$, which
        determines the outer boundary condition 
        of the ZEBRA envelope. 
        The left and right panels
        adopt the AGN disk models of
        \cite{SG03} and \cite{TQM05},
        respectively. 
        }
	\label{Fig:r}
\end{figure*}

We adopt \cite[][SG]{SG03} and \cite[][TQM]{TQM05} 
models to construct the AGN
disk, setting the fiducial viscosity 
parameter as $\alpha=0.1$ and the SMBH
accretion rate as 
$\dot{M}=0.1(\dot{M}_{\rm{Edd}}/\eta)$\footnote{
Variations in $\alpha$ and 
$\dot{M}$ significantly shift the accretion
mode at a given disk radius, as these parameters
govern the AGN disk density profile and vertical
scale height.}, where the radiative
efficiency $\eta=0.1$, and we employ the 
\emph{pAGN} code to calculate the disk 
radial structure 
\citep[][with the TQM disk parameters adopting
fiducial values in this work]{Gangardt24}. We 
take into account the reduction of AGN disk 
density due to gap formation induced by sBH
gravitational torque \citep{Kanagawa18}.
Figure \ref{Fig:r} presents the relative magnitudes
of the photon-trapping radius and the
circularization radius across the parameter space
of AGN disk radius and SMBH mass for both the 
SG and TQM disk model. The distinct accretion 
modes manifest as clearly separated regions.
Specifically, envelope-mode accretion
($r_{\rm{cir}}<r_{\rm{tr}}$) is favored in 
the inner disk region, where high ambient density 
leads to large $\dot{M}_{\rm{cap}}$ and, hence
large $r_{\rm{tr}}$. In contrast,
disk-mode accretion ($r_{\rm{cir}}>r_{\rm{tr}}$) 
prevails in the outer disk region, where the 
density decreases, and $r_{\rm{tr}}$ becomes 
smaller. In addition, the increase in
$c_s$ in the outer region of 
TQM disk reduces $r_{\rm{rel}}$ and, consequently, 
$r_{\rm{cir}}$, thus extending the envelope-mode
region at large radii. 

\subsection{Review of Zero-Bernoulli Accretion Model}
We adopt the ZEBRA formalism to model the 
circum-sBH accretion envelope in
the regime where $r_{\rm{cir}}<r_{\rm{tr}}$. 
The condition that the global Bernoulli
parameter equals zero yields a 
self-similar solution for the envelope
density, pressure, and specific 
angular momentum profiles \citep{Coughlin14}:
\begin{equation}
\rho(r,\theta) = \rho_0\bigg{(}\frac{r}{r_0}\bigg{)}^{-q}(\sin^2\theta)^{\alpha},
\end{equation}
\begin{equation}
p(r,\theta) = \beta\frac{Gm\rho_0}{r}\bigg{(}\frac{r}{r_0}\bigg{)}^{-q}(\sin^2\theta)^{\alpha},
\end{equation}
\begin{equation}
\ell^{\,2}(r,\theta) = aGmr\sin^2\theta,
\end{equation}
\textbf{satisfying the global Bernoulli
parameter}
\begin{equation}
B=-\frac{G m }{r}+ \frac{\ell^{\,2} \csc^2 \theta}{2 r^2} + \frac{\gamma}{\gamma-1}\frac{p}{\rho}=0,
\label{Be}
\end{equation}
where $r$ is the radius from the central sBH, 
$\theta$ is the polar angle, $q$ is the 
structural parameter, and the 
dimensionless structure parameters are
\begin{equation}
\alpha = \frac{1-q(\gamma-1)}{\gamma-1}, \label{alphaeq}
\end{equation}
\begin{equation}
\beta = \frac{\gamma-1}{1\mathbf{+ \gamma}-q(\gamma-1)}, \label{betaeq}
\end{equation}
\begin{equation}
a = 2\frac{1-q(\gamma-1)}{1+\gamma-q(\gamma-1)}. \label{aeq}
\end{equation}
Here, $r_0$ is a characteristic 
inner radius of the envelope,
$\rho_0$ is the density at that 
radius (and $\theta=\pi/2$), and 
$\gamma$ is the adiabatic index 
of the gas. For a central 
black hole with mass $m$, 
the total mass and angular 
momentum of the ZEBRA envelope 
can be calculated via $\mathscr{M} = \int\rho\,{dV}$
and $\mathscr{L} = \int\ell\,\rho\,{dV}$, 
where $dV$ is a volume element, 
and the integral is taken over 
the whole fluid until reaching 
the outer boundary of the envelope, 
$\mathscr{R}$, which gives
\begin{equation}
\mathscr{M} = C_{M}\frac{\rho_0}{r_0^{\,-q}}
\mathscr{R}^{\,-q+3}, \label{goodM}
\end{equation}
and
\begin{equation}
\mathscr{L} = C_{L} \frac{\rho_0\sqrt{{a}Gm}}{r_0^{\,-q}}
\mathscr{R}^{\,-q+7/2}, \label{goodL}
\end{equation}
where 
\begin{equation}
C_{M}(q) = \frac{2\pi^{3/2} \Gamma(\alpha+1)}{(3-q) \Gamma(\alpha+3/2)}, \qquad
C_{L}(q) = \frac{2\pi^{3/2} \Gamma(\alpha+3/2)}{(7/2-q) \Gamma(\alpha+2)}, 
\end{equation}
are only functions of $q$.

In ZEBRA model, the accretion of envelope 
gas onto the central black hole is assumed to 
originate from stochastic fluctuations of the 
inflow near the inner boundary $r_0$. 
Adopting a freefall velocity $v_r \sim
\sqrt{Gm/r}$ and a spherical accretion geometry,
we estimate the mass accretion rate,
$\dot{m}_{\rm{acc}} = 4\pi{r_0^2}\rho{v_{r_0}}$, as
\begin{equation}\label{macc}
\dot{m}_{\rm{acc}} = 4\pi \delta \rho_0 \sqrt{G m}r_0^{3/2},
\end{equation}
where the dimensionless parameter $\delta$
encapsulates the uncertainties in the 
accretion geometry and the radial 
inflow velocity.
Throughout this paper, we adopt
$r_0= 10 r_g$ and $\delta=0.05$ as 
fiducial values following \cite{Coughlin14}; 
the dependence of the sBH-envelope evolution
on these parameters is explored in 
Appendix \ref{App}. The 
accretion flow releases gravitational
binding energy, a fraction of which 
powers a fast, low-density outflow 
(likely a jet) along the funnel region 
of the envelope. The jet luminosity is 
quantified as 
$L_j = \epsilon\dot{m}_{\rm{acc}}c^2$, with 
$\epsilon$ denoting the energy 
conversion efficiency of the accretion 
flow. 

The ZEBRA envelope would simultaneously 
undergo gas inflow or outflow across 
its outer boundary $\mathscr{R}$ and accretion onto 
sBH from its inner boundary
$r_0$. Consequently, the coupled evolution of the envelope $\mathscr{M}$,
$\mathscr{L}$, and the sBH mass $m$ is governed by
\begin{gather}
\dot{\mathscr{M}} = \dot{M}_{I/O}-\dot{m}_{\rm{acc}}, \label{dM} \\[1ex]
\dot{\mathscr{L}} = \dot{L}_{I/O}, \\[1ex]
\dot{m} = \dot{m}_{\rm{acc}}, \label{dm}
\end{gather} 
where $\dot{M}_{I/O}$ and $\dot{L}_{I/O}$ denote the net rate associated
with inflow or outflow, and we neglect angular momentum loss via accretion onto sBH, since the
specific angular momentum at $r_0$ is negligible 
compared to that at large radii ($r_0 \ll
\mathscr{R}$). In the inflow state, the
mass and angular momentum rates are set to 
the sBH capture rates from the AGN disk:
$\dot{M}_{I}=\dot{M}_{\rm {cap}}$ and 
$\dot{L}_{I}=\dot{L}_{\rm {cap}}=
0.5 \dot{M}_{\rm {cap}} r_{\rm{rel}}^2 \Omega_{\rm K}$,
where the specific angular momentum of the 
inflow is \(v_{\rm{rel}}(r_{\rm{rel}} ) r_{\rm{rel}}\).

\subsection{Radiation Cooling Outer Boundary}
Within the ZEBRA envelope, energy is transported primarily via turbulent
advection. The associated luminosity is approximated as 
$L_\text{a}=4 \pi y r^2 p v$, where $v=\sqrt{p/\rho}$ is the local
sound speed, and $y$ is a parameter quantifying the efficiency
of radial advection, which is adopted as $y=1$ for simplicity. 
At large radii of the
envelope, where $v$ declines, photons decouple from the gas and escape 
rather than being trapped, enabling efficient radiative cooling. Consequently,
Eddington-limited radiation diffusion dominates over advection in the outer
envelope. The outer boundary is therefore determined by  
$L_\text{a} \sim L_\text{Edd}=4 \pi G c m/\kappa$ 
\citep{Coughlin14}, yielding
\begin{equation}
\mathscr{R} = \left(\frac{y\kappa\beta\sqrt{a}(3-q)}
{4\pi{c}}\mathscr{M}\sqrt{G m}\right)^{2/5}. \label{mathscrR} 
\end{equation}
After solving the expression of $\rho_0$ from Equation
\eqref{goodM} and \eqref{mathscrR}, one can give the accretion
rate of the sBH as
\begin{equation}
\dot{m}_{\rm{acc}} = \delta\,\chi^{3/2-q}\mathscr{M}\sqrt{Gm}\bigg{(}\frac{2Gm}{c^2}\bigg{)}^{3/2-q} \bigg{(}\frac{y\sigma_T}{4\pi{c}m_p}\mathscr{M}\sqrt{Gm}\bigg{)}^{-\frac{2}{5}(3-q)}h(q), \label{mdot}
\end{equation}
where $\chi=r_0/(2r_g)$ and
\begin{equation}
h(q) \equiv \frac{2}{\sqrt{\pi}}\frac{\Gamma(\alpha+3/2)(3-q)}{\Gamma(\alpha+1)}\left[(3-q)\sqrt{a} \beta \right]^{-\frac{2}{5}(3-q)},
\end{equation}
which is a function only of $q${ and $\gamma$}. 
Combining Equations \eqref{goodM}, \eqref{goodL}, and 
\eqref{mathscrR}, we obtain
\begin{equation}\label{qc}
\left(\frac{y\kappa}{4\pi{c}}\right)^{1/6}
\frac{\mathscr{M}\sqrt{Gm}}{\mathscr{L}^{5/6}}=
\frac{C_{M}^{5/6}}
{\beta^{1/6}a^{1/2}(3-q)^{1/6}C_{L}^{5/6}},
\end{equation} 
which uniquely determines the structural parameter $q$ for
a given pair of the total mass $\mathscr{M}$ and angular 
momentum $\mathscr{L}$; once $q$ is obtained,
the outer radius $\mathscr{R}$ follows directly from Equation
\eqref{mathscrR}. 

As the accretion process proceeds, 
the envelope mass increases, driving the outward 
expansion of its outer boundary $\mathscr{R}$. 
However, the size of the circum-sBH envelope 
cannot grow without limit. 
If \(\mathscr{R}>r_{\text{rel}}\), the
gravity of the central SMBH, the shear motion of the 
AGN disk gas, and the ambient gas pressure become 
nonnegligible and even dominate the global 
Bernoulli parameter (Equation \eqref{Be}), 
rendering \(B=0\) and the corresponding
ZEBRA solution invalid. In these outer regions, 
the sBH gravity is insufficient to bind the 
envelope gas. After the envelope reaches 
\(\mathscr{R}=r_{\text{rel}}\), 
two concurrent effects tend to drive 
its further expansion: 
first, the ongoing sBH accretion consumes envelope 
mass while removing little angular momentum, thereby 
raising the specific angular momentum of the envelope; 
second, the sustained inflow at 
$\mathscr{R}$ continues to inject angular momentum,
which drives the envelope outward. However, 
gas beyond \(r_{\text{rel}}\) is no longer 
gravitationally bound to the sBH and effectively 
becomes part of the ambient medium, which can be 
treated as gas expelled from the ZEBRA envelope 
in the form of an outflow.
Numerical simulations show that such outflows 
can take the form of convective winds that 
efficiently strip mass from the sBH 
gravity-dominated sphere \citep{Whitehead25}.

Therefore, considering the combined regulation 
of SMBH gravity and AGN disk gas, we assume that (i) the 
maximum outer radius of the ZEBRA envelope is
set by $\mathscr{R}_{\text{max}}=r_{\text{rel}}$, (ii)
the corresponding envelope mass, angular momentum, 
and sBH accretion rate are given by
\begin{equation}\label{MC}
\mathscr{M}_{\text{c}}=\frac{4\pi{c}}{y\kappa\beta\sqrt{a}(3-q)}
\left(G m\right)^{-1/2} r_{\text{rel}}^{5/2},
\end{equation} 
\begin{equation}\label{LC}
\mathscr{L}_{\text{c}}=\frac{4\pi{c}}{y\kappa\beta(7/2-q)}
\frac{\Gamma(\alpha+3/2)^2}{\Gamma(\alpha+1)\Gamma(\alpha+2)}
r_{\text{rel}}^{3},
\end{equation} 
\begin{equation}\label{maccC}
\dot{m}_{\rm{acc,c}} = \delta \frac{(4\pi)^2 c}{y\kappa\beta\sqrt{a}(3-q) C_{M}}
\frac{r_{\text{rel}}^{q-1/2}}{r_0^{q-3/2}},
\end{equation} 
and (iii) after reaching $\mathscr{R}_{\text{max}}$, 
the net mass flow across the outer boundary reverses from 
inflow to outflow. Note that near $r_{\text{rel}}$, the 
external environment significantly modifies the boundary
layer, which potentially leads to these assumption 
being incorrect, and represents a limitation of our model. 

Through adaptive evolution, we construct $\mathscr{R}$ 
such that it maintains $r_{\text{rel}}$, and the envelope 
launches an outflow to carry away the residual angular 
momentum, thereby sustaining steady
accretion onto the sBH. Assuming that the outflow
carries the local specific angular momentum at the 
envelope outer boundary,
$\sqrt{a G m r_{\text{rel}}}$,
the outflow mass rate is related to its angular 
momentum rate by
$\dot{M}_{O}=\dot{L}_{O}/\sqrt{a G m r_{\text{rel}}}$.
As discussed in Appendix \ref{App}, the 
evolution of the sBH-envelope system is largely
insensitive to the set of outflow specific angular 
momentum.
Given that $\mathscr{M}_{\text{c}}$ and 
$\mathscr{L}_{\text{c}}$
depend only on $m$ and $q$, we obtain
\begin{equation}\label{dMc}
\dot{\mathscr{M}}_{\text{c}}=
\frac{\partial \mathscr{M}_{\text{c}}}{\partial q} \dot{q}+
\frac{\partial \mathscr{M}_{\text{c}}}{\partial m} \dot{m},
\end{equation}
\begin{equation}\label{dLc}
\dot{\mathscr{L}}_{\text{c}}=
\frac{\partial \mathscr{L}_{\text{c}}}{\partial q} \dot{q}+
\frac{\partial \mathscr{L}_{\text{c}}}{\partial m} \dot{m}.
\end{equation}
By combining Equations \eqref{dM}-\eqref{dm} and Equations
\eqref{dMc}-\eqref{dLc}, the coevolution of parameters
$m$, $\mathscr{M}_{\text{c}}$, $\mathscr{L}_{\text{c}}$ 
and $q$ can be derived.

Equation \eqref{MC} indicates a monotonic 
increase of $q$ with $\mathscr{M}$, while 
Equation \eqref{maccC} shows that $\dot{m}_{\rm{acc}}$ 
is positively correlated with $q$, with the term 
\((r_{\text{rel}}/r_0)^q\) dominating the dependence. 
Consequently, $\dot{m}_{\rm{acc}}$ declines secularly 
as $\mathscr{M}$ is gradually depleted and $q$ 
decreases accordingly. Once 
$\dot{m}_{\rm{acc}}$ drops below the Eddington-limited rate
$\dot{M}_{\text{Edd}}/\eta$, the accretion power released becomes
insufficient to balance radiation cooling, triggering the 
collapse of the ZEBRA envelope into a thin disk \citep{Eyles-Ferris22}.
This collapse eliminates the  
shielding effect previously exerted
by the envelope at $r_{\rm{rel}}$, thereby enabling hyper-Eddington 
inflow from the ambient AGN disk gas to resume, i.e., 
$\dot{M}_{I}=\dot{M}_{\rm {cap}}$. Consequently, both 
$\mathscr{M}$ and $\mathscr{L}$ of the ZEBRA envelope increase, and 
the sBH restarts hyper-Eddington accretion.

\subsection{Pressure-equilibrium Outer Boundary}
\label{PE}
In the conventional ZEBRA model, the outer boundary of the 
envelope $\mathscr{R}$ is determined by the condition 
that radiative diffusion balances advection, i.e.,
the radius at which photons decouple from the 
envelope and escape. However, this cooling-dominated 
boundary condition rests on the assumption that 
the escaping photons can freely stream outward 
against the inflowing gas, which breaks down
in the extremely dense environment of AGN 
disk: the inward advection by 
the infalling gas is so strong that even 
photons otherwise escaping the envelope become trapped 
within the ambient flow.
Consequently, when $r_{\text{rel}}<r_{\text{tr}}$ 
(the red region in Figure \ref{Fig:r}), 
the ZEBRA envelope remains fully photon-trapped 
all the way out to the sBH gravity-dominated radius,
and radiative diffusion cooling ceases to be a 
viable outer boundary condition. In this regime, we 
instead argue that the outer boundary of the envelope 
is set by the ram pressure of the ambient inflow. 

At the outer boundary $\mathscr{R}$, this
pressure equilibrium reads
\begin{equation}\label{Peq}
P(\mathscr{R})=P_{\text{rel}}\left(\frac{\mathscr{R}}{r_{\text{rel}}}\right)^{-x}
=\beta\frac{Gm\rho_0}{\mathscr{R}}\bigg{(}\frac{\mathscr{R}}{r_0}\bigg{)}^{-q},
\end{equation} 
where $P_{\text{rel}}$ denotes the pressure of 
the external AGN disk gas, approximated as 
\begin{equation}
P_{\text{rel}}=\tilde{\rho} (v_{\rm{rel}}^{2}+c_{s}^{2}),
\end{equation}
with the radial pressure 
profile of the inflowing medium 
between \(\mathscr{R}\) and 
\(r_{\rm{rel}}\) following a 
power law of index $x$, which 
we take as $x=2.5$ for freefall gas; 
the evolution of the sBH-envelope system is 
only weakly sensitive to $x$, as shown
in Appendix \ref{App}. 
For simplicity,
we evaluate the equilibrium at 
the midplane to estimate the 
envelope outer radius. From Equation \eqref{Peq}, the 
inner density is expressed as
\begin{equation}
\rho_0=\frac{P_{\text{rel}} r_{\text{rel}}^x}{\beta Gm}r_0^{-q} \mathscr{R}^{\,q-x+1}.
\end{equation}

Substituting the combination $\rho_0/r_0^{-q}$ into 
Equations \eqref{goodM} and \eqref{goodL}, the total 
envelope mass and angular momentum are expressed as
\begin{equation}
\mathscr{M} = C_{M}\frac{P_{\text{rel}} r_{\text{rel}}^x}{\beta Gm}
\mathscr{R}^{\,4-x}, \label{MP}
\end{equation}
and
\begin{equation}
\mathscr{L} = C_{L} \sqrt{{a}Gm} \frac{P_{\text{rel}} r_{\text{rel}}^x}{\beta Gm}
\mathscr{R}^{\,9/2-x}. \label{LP}
\end{equation}
Solving for the outer radius gives
\begin{equation}\label{RP}
\mathscr{R}=\frac{C_{M}^2}{C_{L}^2aGm}\left(\frac{\mathscr{L}}{\mathscr{M}}\right)^2.
\end{equation}
Rearranging Equations \eqref{MP}, \eqref{LP}, and 
\eqref{RP} yields a scaling relation analogous to
Equation \eqref{qc} that determines the structure 
parameter $q$ from $\mathscr{M}$ and $\mathscr{L}$ 
alone:
\begin{equation}
\left[\frac{(Gm)^{5-x}}{P_{\text{rel}} r_{\text{rel}}^x}\right]^{\frac{1}{9-2x}}
\frac{\mathscr{M}}{\mathscr{L}^{\frac{8-2x}{9-2x}}}
=(a^{4-x}\beta)^{-\frac{1}{9-2x}} C_M C_L^{-\frac{8-2x}{9-2x}}.
\end{equation}
Meanwhile, the sBH accretion rate is given by
\begin{equation}\label{mdotp}
\dot{m}_{\rm{acc}} =4\pi \delta 
\frac{P_{\text{rel}} r_{\text{rel}}^x}{\beta \sqrt{Gm}}r_0^{3/2-q} \mathscr{R}^{\,q-x+1}.
\end{equation}
Note that the pressure equilibrium 
condition is a simplification; a fully 
self-consistent treatment requires 
incorporating the mass, momentum, and energy 
of the external AGN disk gas into the 
governing equations, which would
break the ZEBRA self-similarity. We 
therefore adopt pressure equilibrium
as a physically motivated outer boundary 
condition, while recognizing that it may 
not be exactly realized.

In the same way, when the ZEBRA 
envelope expands to the sBH gravity-dominated 
radius, we set $\mathscr{R}=r_{\text{rel}}$. 
Under this limiting condition,
the corresponding envelope mass, 
angular momentum, and sBH accretion 
rate are given by
\begin{equation}\label{Mp}
\mathscr{M}_{\text{p}}=C_M \frac{P_{\text{rel}} r_{\text{rel}}^4}{\beta Gm},
\end{equation} 
\begin{equation}\label{Lp}
\mathscr{L}_{\text{p}}= C_{L} \sqrt{{a}Gm} \frac{P_{\text{rel}} r_{\text{rel}}^{9/2}}{\beta Gm},
\end{equation} 
\begin{equation}\label{maccP}
\dot{m}_{\rm{acc,p}} =4\pi \delta 
\frac{P_{\text{rel}} r_{\text{rel}}^{q+1}}{\beta \sqrt{Gm} r_0^{q-3/2}}.
\end{equation}
The subsequent evolution of the system then 
follows the same self-regulated cycle 
described in the previous subsection: 
the envelope is maintained at
$\mathscr{R}=r_{\text{rel}}$ via outflow, with 
its mass and angular momentum governed by 
Equations \eqref{dMc} and \eqref{dLc},
where $\mathscr{M}_{\text{c}}$ and 
$\mathscr{L}_{\text{c}}$ are now replaced 
by $\mathscr{M}_{\text{p}}$ and 
$\mathscr{L}_{\text{p}}$,
until the sBH accretion rate declines to the 
Eddington limit, at which point the net mass 
flux at the outer boundary reverses back 
to inflow.

\section{Structure and Evolution of Circum-sBH Envelope}
\label{Sec3}
To model the temporal evolution of the ZEBRA envelope, we
first prescribe its initial conditions, specifically, its
mass and angular momentum. 
Upon embedding an sBH into the AGN disk, the
ambient gas begins to fall gravitationally toward the 
sBH. Gas closest to the sBH possesses insufficient
relative specific angular momentum to support a circular
orbit and, thus, plunges directly into 
the black hole. By contrast, gas farther away with specific
angular momentum exceeding the circularization value at 
$r_0$ accumulates to form a rotationally supported
envelope. We therefore define that the ambient gas
within a radius $r_{\rm{c,0}}$, of which the corresponding
circularization radius equals the 
inner boundary $r_{0}$, forms the initial envelope. 
From Equation \eqref{rcir}, $r_{\rm{c,0}}$ is given by  
\begin{equation}
r_{\rm{c,0}}=\left(4\frac{m}{M}r_{0}R^3\right)^{1/4},
\end{equation}
and the corresponding initial mass and angular momentum of 
the ZEBRA envelope are
\begin{equation}
\mathscr{M}_{\rm{ini}}=\frac{4}{3}\pi \rho r^3_{\rm{c,0}},
\end{equation}
and
\begin{equation}
\mathscr{L}_{\rm{ini}}=\mathscr{M}_{\rm{ini}} 
\sqrt{G m r_{\rm{0}}}.
\end{equation}
For the hyper-Eddington envelope, we set 
$\kappa=0.34 \,\text{cm}^2\,\text{g}^{-1}$ 
and $\gamma=4/3$. Since 
$\dot{M}_{I} \propto 4 \pi \rho 
r^2 v_r \propto r^{3/2}$, and the inflow
dynamical timescale scales as 
$t_{\text{dyn}}=r/v_r \propto r^{3/2}$, the 
mass inflow rate grows as 
$\dot{M}_{I} \propto t$ at the onset of the 
sBH-envelope formation, and the corresponding 
angular momentum inflow rate grows as 
$\dot{L}_{I}=0.5\dot{M}_{I} r^2 \Omega_{\rm K}
\propto t^{7/3}$. These rates continue to increase
until the gas initially at $r_{\rm{rel}}$ falls 
into the envelope at $t=r_{\rm{rel}}/v_r$; 
thereafter, the inflow rate settles to the 
steady capture rate and remains constant. 

In this section, we present the structure and 
evolution of a circum-sBH envelope using three
representative cases, all computed within 
the SG disk model: 
(i) Pressure-equilibrium outer boundary 
($r_{\text{tr}} > r_{\text{rel}}$):
A $10 M_\odot$ sBH is embedded at $10^3 R_{g}$ 
in an AGN disk around a $10^8 M_\odot$ SMBH. 
In this case, the outer boundary follows the
pressure-equilibrium condition.
(ii) Cooling-dominated outer boundary 
($r_{\text{tr}} < r_{\text{rel}}$): A 
$10 M_\odot$ sBH is embedded at $10^4 R_{g}$ 
in an AGN disk around a $10^7 M_\odot$ SMBH.
Here, the outer boundary is 
set by radiative cooling. 
(iii) Gravitationally unstable envelope
($r_{\text{tr}} < r_{\text{rel}}$): A 
$10 M_\odot$ sBH is embedded at $10^4 R_{g}$ 
in an AGN disk around a $10^8 M_\odot$ SMBH.
In this configuration, the envelope mass 
$\mathscr{M}$ exceeds the sBH mass 
$m$ during the evolution, triggering
GI in the envelope.

\begin{figure*}
	\begin{center}
	\includegraphics[width=0.99\textwidth]{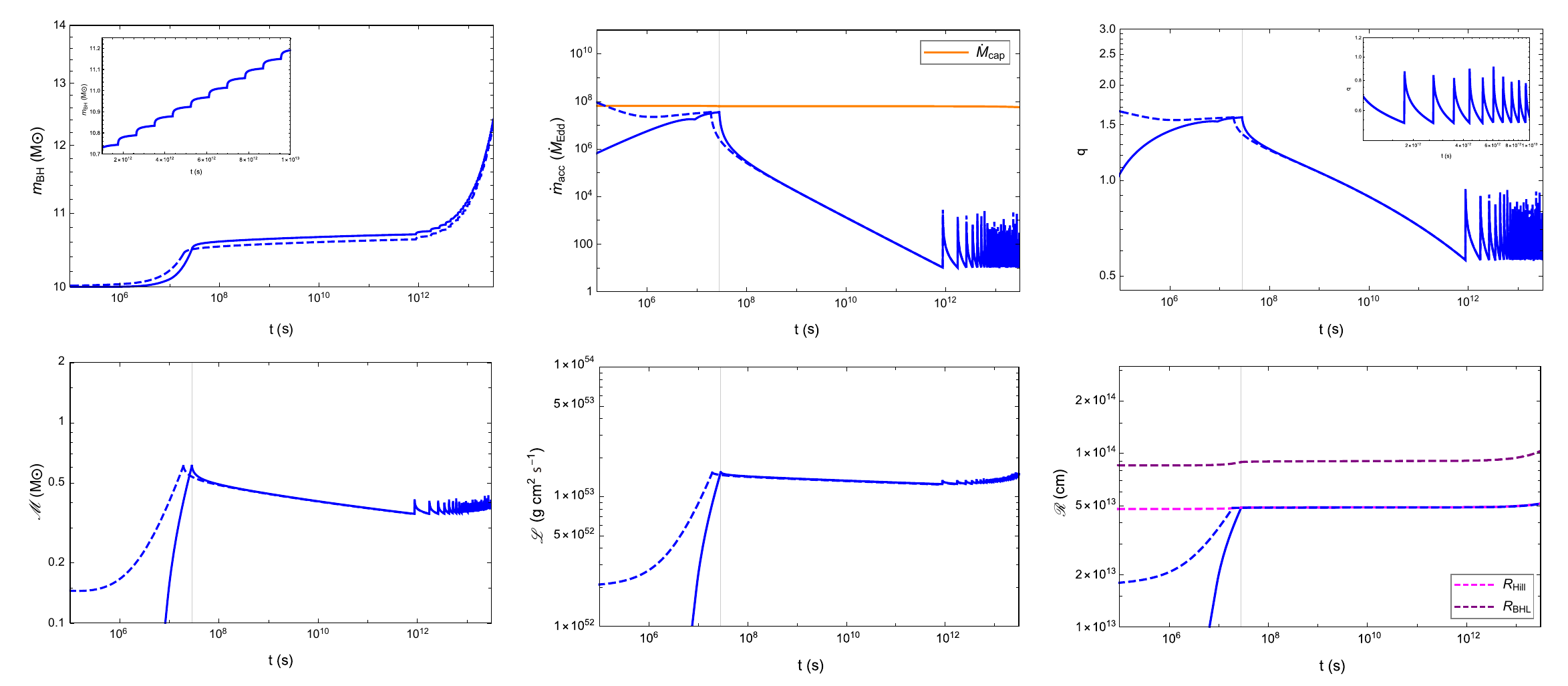}
	\end{center}
	\caption{Evolution of an sBH-ZEBRA envelope system under 
		the pressure-equilibrium outer boundary condition. 
		The accretion system consists of a 
		$10 M_\odot$ sBH embedded at $10^3 R_{g}$ in
		an AGN disk around a $10^8 M_\odot$ SMBH, 
		modeled with the SG disk prescription. 
		The six panels show the 
		evolution of the sBH mass $m$, the sBH mass 
		accretion rate $\dot{m}_{\rm{acc}}$, 
		and the ZEBRA envelope 
		parameters, $q$, $\mathscr{M}$, $\mathscr{L}$ and 
        $\mathscr{R}$, respectively. The vertical gray 
        line in each panel marks the time at which the
        envelope reaches the limiting radius
        $\mathscr{R}=r_{\text{rel}}$. The 
        dashed lines show the evolution for an 
        alternative initial condition, where
        the initial envelope mass and angular momentum 
        are set equal to the gas content enclosed 
        within the sBH gravity-dominated sphere.
        The orange line denotes the sBH mass capture
        rate from the AGN disk, while the magenta 
        and purple dashed lines indicate the sBH's 
        Hill radius and BHL radius, respectively. 
        The insets in the $m$ and $q$ panels provided
        magnified views of the self-regulated 
        evolutionary phase. }
	\label{Fig:PE}
\end{figure*}

\begin{figure*}
	\begin{center}
		\includegraphics[width=0.99\textwidth]{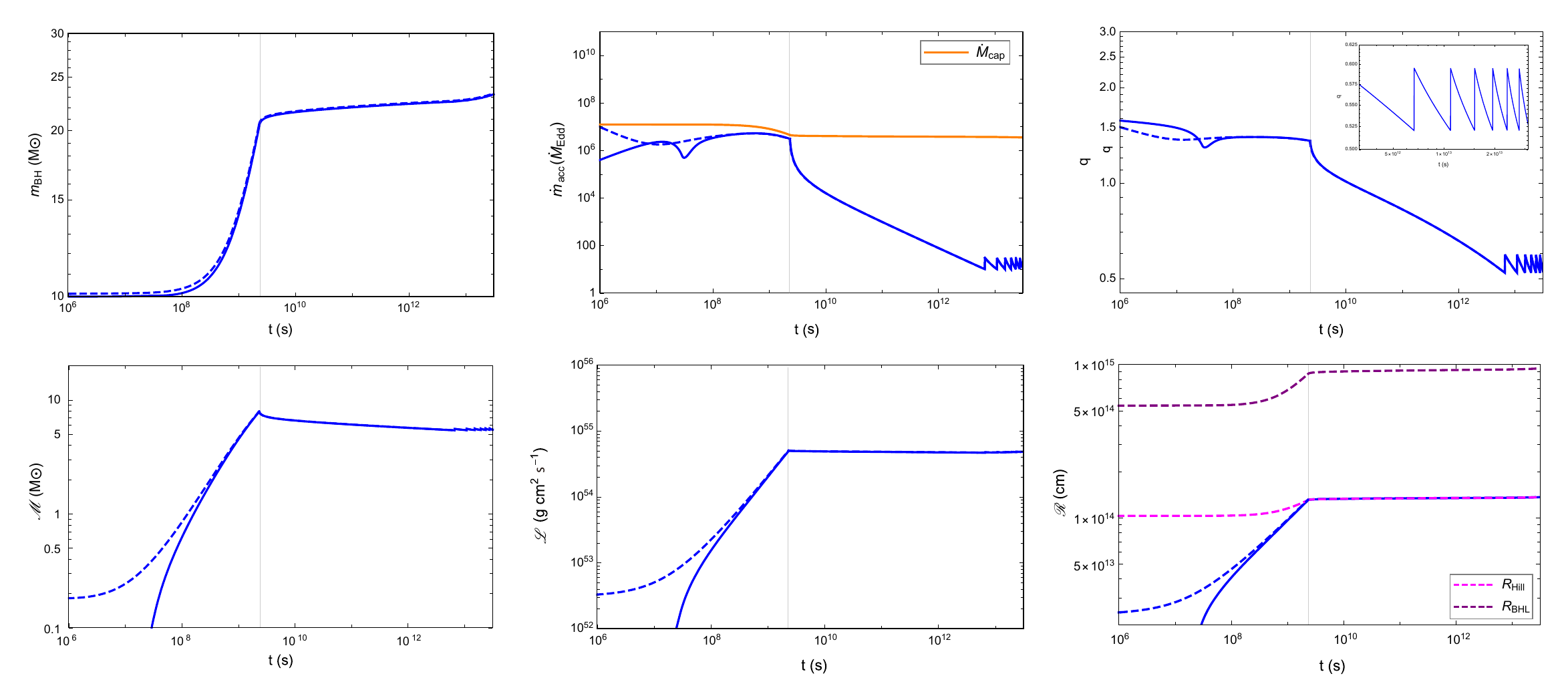}
	\end{center}
	\caption{Evolution of an sBH-ZEBRA envelope system 
		under the photon-trapping boundary condition. 
		The accretion system consists of a $10 M_\odot$ 
		sBH embedded at $10^4 R_{g}$ in an AGN disk 
		around a $10^7 M_\odot$ SMBH. The layout is 
		identical to that of Figure \ref{Fig:PE}.}
	\label{Fig:PT} 
\end{figure*}

\begin{figure*}
	\begin{center}
		\includegraphics[width=0.8\textwidth]{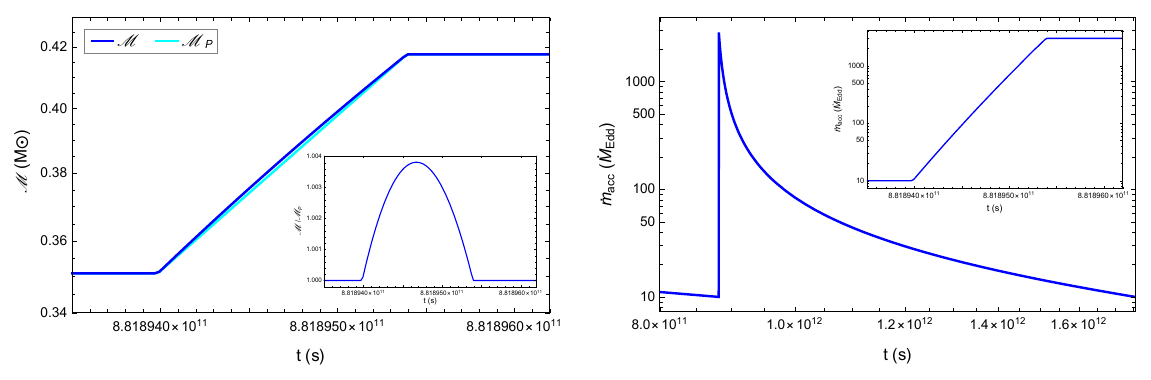}
	\end{center}
	\caption{Self-regulated cyclic evolution of the 
	ZEBRA envelope. The panels present a magnified segment of 
	the envelope mass $\mathscr{M}$ and the sBH mass 
	accretion rate $\dot{m}_{\rm{acc}}$, 
	extracted from Figure \ref{Fig:PE}, focusing on
	the epoch when $\dot{m}_{\rm{acc}}$ 
	first declines to the Eddington limit.
	At this stage, the net mass flux at the envelope's outer boundary 
	transitions from outflow to inflow, triggering regrowth of the
	envelope mass. Once the envelope evolves to the
	state where $\mathscr{M}=\mathscr{M}_{\text{p}}$,
	the inflow reverses back to outflow. The inset in the 
	left panel shows the variation of 
	$\mathscr{M}/\mathscr{M}_{\rm{p}}$ during the inflow-recovery
	phase, while the inset in the right panel highlights the 
	steep rise $\dot{m}_{\rm{acc}}$ as the inflow resumes.
 }
	\label{Fig:PEM}
\end{figure*}

\begin{figure*}
	\begin{center}
	\includegraphics[width=0.7\textwidth]{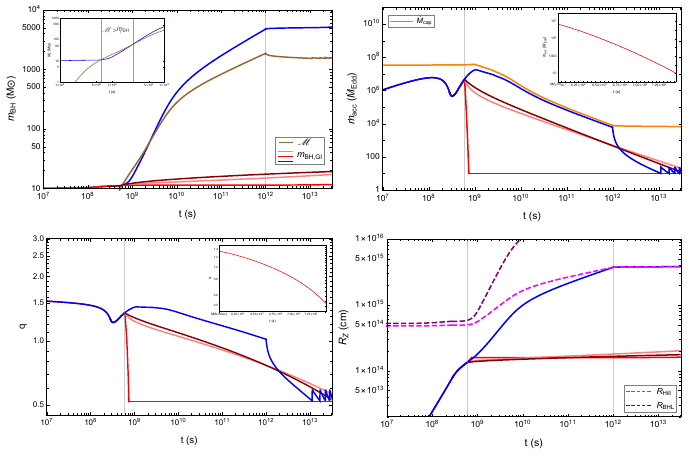}
	\end{center}
	\caption{Evolution of an sBH–ZEBRA envelope system 
	with gravitational instability (GI) in the massive 
	envelope. The accretion system consists of
	a $10 M_\odot$ sBH embedded at $10^4 R_{g}$
	in an AGN disk around a $10^8 M_\odot$ SMBH. 
	The blue lines show the parameter
    evolution when GI 
    is neglected, while the red lines show the evolution
    when GI is triggered; the brown line in the first 
    panel denotes the envelope mass $\mathscr{M}$ for
    the GI-neglected case. When $\mathscr{M}=m$, different
    red-colored lines adopt different prescriptions for
    $\dot{\mathscr{M}}$ and $\dot{\mathscr{L}}$ to 
    mimic the GI effect.
    The inset in the first panel presents a magnified 
    view of the evolution during the epoch when 
    $\mathscr{M}$ approaches and subsequently 
    exceeds $m$; while the insets in the second and 
    third panels show the rapid evolution 
    of $\dot{m}_{\text{acc}}$ and $q$ induced by GI. 
    The vertical gray lines at 
    $6.0\times10^8\s$ and $1.0\times10^{12}\s$
    mark the times when $\mathscr{M}=m$ and 
    $\mathscr{R}=r_{\text{rel}}$, respectively.
    }
	\label{Fig:GI}
\end{figure*}

\subsection{Early Hyper-Eddington Growth}
The mass capture rate of the embedded sBH 
is hyper-Eddington: for case (i), it equals 
$6.4\times10^7\dot{M}_{\text{Edd}}$
while for case (ii), $\dot{M}_{\text{cap}}=
1.2\times10^7\dot{M}_{\text{Edd}}$. 
As a direct consequence, the ZEBRA 
envelope undergoes rapid growth and expansion, with 
its mass $\mathscr{M}$, angular momentum $\mathscr{L}$ 
and outer boundary radius $\mathscr{R}$ all increasing 
rapidly, as shown in Figures \ref{Fig:PE} and 
\ref{Fig:PT}. Concurrently, the sBH itself accretes at 
a hyper-Eddington rate $\dot{m}_{\rm{acc}}$, leading to
rapid mass growth. Specifically, in case (i), the 
sBH mass increase to $10.5M_\odot$ within $1$ year,
while in case (ii), it reaches $20.4M_\odot$ 
within $100$ years.
During this steady hyper-Eddington accretion state,
the structural parameter $q$ remains approximately 
constant at $\sim 1.5$, and the sBH accretion rate
closely tracks the mass capture rate \citep{Begelman17}.
This behavior is indeed reproduced in Figures 
\ref{Fig:PE} and \ref{Fig:PT}.

Both case (i) and (ii) rapidly evolve to a 
state $\mathscr{R}=r_{\rm{rel}}$, after which 
this relation is maintained under the combined 
constraints of the SMBH tidal gravity, the 
Keplerian shear, and the gas pressure of the 
AGN disk. As the sBH continues to accrete, 
its envelope loses mass and angular momentum 
through outflow at the outer boundary to preserve 
the structural stability of the system.
Figures \ref{Fig:PE} and \ref{Fig:PT} show that 
$q$ and $\dot{m}_{\rm{acc}}$ decrease
correspondingly during this phase. 
As $q$ approaches $0.5$, the sBH mass accretion
rate drops significantly to only tens to hundreds
of $\dot{M}_{\rm{Edd}}$, and it is no longer 
hyper-Eddington. This reduced accretion rate 
slows the mass growth of the sBH considerably.
For instance, when the accretion rate declines 
to $10\dot{M}_{\text{Edd}}$,
the sBH mass has increased by only $0.2M_\odot$ 
at $8.8\times10^{11}\s$ in case (i), and by
$2.1M_\odot$ at $6.7\times10^{12}\s$ in case (ii). 
Meanwhile, the reduced $\dot{m}_{\rm{acc}}$
lowers the required mass and angular momentum 
loss from the envelope. Consequently, 
throughout the evolution stage with
$\mathscr{R}=r_{\rm{rel}}$, all parameters 
except $\dot{m}_{\rm{acc}}$ and $q$ change
very little, forming a plateau 
feature in $\mathscr{M}$. A qualitatively 
similar quasi-steady Hill mass has been 
found in the adiabatic hydrodynamical 
simulations of \citep{Whitehead25}\footnote{
We note that the simulations 
omit accretion onto the sBH and radiation 
feedback, so their steady state represents 
a convective inflow-outflow balance, whereas our 
plateau arises from the geometric constraint
$\mathscr{R}=r_{\rm{rel}}$ combined with the 
slow decline driven by sBH accretion.}.

\subsection{Self-regulated Evolution}
When the sBH accretion rate decreases to 
the Eddington limit, 
the released accretion power is no longer
sufficient to support the ZEBRA envelope 
against radiation cooling reaching the 
Eddington luminosity $L_{\text{Edd}}$
at its outer boundary, and the envelope 
collapses in the absence of continued
hyper-Eddington mass and angular momentum
injection \citep{Eyles-Ferris22}. At this
juncture, we propose that the captured gas 
from the AGN disk reinitiates a powerful 
inflow, restoring the hyperaccreting state 
of the ZEBRA envelope.

The left panel of Figure \ref{Fig:PEM} presents a 
magnified view of the envelope mass $\mathscr{M}$ 
evolution around the epoch when the 
sBH accretion rate first falls to 
$10 \dot{M}_{\rm{Edd}}$ in case (i). The envelope mass
raises rapidly as the mass capture rate is
hyper-Eddington. However, $\mathscr{M}$ cannot grow 
indefinitely, as the SMBH gravity and the AGN disk 
constrain the envelope outer boundary.
Rather than modeling the detailed 
feedback and transient evolution, 
we assume that after the envelope accretes ambient 
mass and angular momentum via inflow, it  
eventually settles a new steady state 
$\mathscr{R}=r_{\rm{rel}}$, and its mass 
and angular momentum follow
Equations \eqref{Mp} and \eqref{Lp}.
By equating the evolving $\mathscr{M}$ to the
steady-state mass $\mathscr{M}_{\text{p}}$,
we obtain a recovery timescale of 
$1.4\times10^6\s$ for the ZEBRA envelope. 
Subsequently, the envelope mass and angular 
momentum continuously decrease to 
maintain its structural stability. 

During the inflow stage, the structural 
parameter $q$ increase with $\mathscr{M}$, 
rising from $0.56$ to $0.95$ over the course 
of the inflow epoch, as shown in inset of 
the $q$-panel in Figure \ref{Fig:PE}. 
Owing to the positive correlation between 
$q$ and $\dot{m}_{\text{acc}}$, 
the sBH mass accretion rate correspondingly 
rises to a super-Eddington value, as demonstrated in
the inset of the $\dot{m}_{\text{acc}}$ panel in Figure 
\ref{Fig:PEM}. Thereafter, $\dot{m}_{\text{acc}}$ 
declines slowly, and the sBH mass growth proceeds
rapidly at first and then slows down, as shown in
Figure \ref{Fig:PE}. 

The sBH-envelope system evolves
until $\dot{m}_{\rm{acc}}$ again reaches the 
Eddington limit. At this point, 
the outflow at the outer boundary of the 
envelope reverses to inflow, returning the envelope
to a hyperaccreting state, and the entire evolution 
enters a new cycle. For case (i), a 
complete self-regulated evolution cycle lasts 
$8.7\times10^{11}\s$, as shown in 
Figure \ref{Fig:PEM}; the envelope mass growth 
phase constitutes only a small 
duty cycle of the total period.
In case (ii), where the photon trapping boundary
condition applies, the late-stage self-regulated 
evolution cycle is similar,
as shown in Figure \ref{Fig:PT},
with a cycle duration of $4.3\times10^{12}\s$ and 
an envelope mass growth duty cycle of 
$2.6\times10^{7}\s$. Because the structural parameter
$q$ can only rise to $0.59$ during inflow, 
the peak sBH mass accretion rate 
can only reach $31 \dot{M}_{\rm{Edd}}$.

To assess the sensitivity of the long-term 
evolution to initial conditions, we repeat 
our calculation with the initial envelope 
mass and angular momentum set to the gas 
content enclosed within the sBH 
gravity-dominated sphere:
\begin{equation}
\mathscr{M}_{\rm{ini}}=\min \left\{\frac{4}{3}\pi \tilde{\rho} r^3_{\rm{rel}},\, 
2 \pi \tilde{\rho} H r^2_{\rm{rel}} \right\}
\end{equation}
under the correction of a vertically 
finite height of the AGN disk, and 
\begin{equation}
\mathscr{L}_{\rm{ini}}= \frac{1}{2} \mathscr{M}_{\rm{ini}} r_{\rm{rel}}^2 \Omega_{\rm K}.
\end{equation}
The resulting evolution is shown by the 
dashed lines in Figures \ref{Fig:PE} and 
\ref{Fig:PT}. In the very early 
stages, the larger initial $\mathscr{M}$ 
and $\mathscr{L}$ cause more vigorous 
evolution, characterized by a higher sBH 
accretion rate and correspondingly greater 
black hole mass growth.
However, the hyper-Eddington inflow soon 
drives the system parameters to values 
far exceeding these initial conditions. 
In other words, both 
$\mathscr{M}_{\rm{ini}}$ and 
$\mathscr{L}_{\rm{ini}}$ are substantially 
smaller than their long-term values, 
rendering the influence of the initial 
conditions negligible. Consequently, the system 
evolution is primarily determined by the 
ambient mass capture rate, and the overall 
evolutionary characteristics remain similar 
across different initial conditions.

\subsection{Gravitational Instability in Envelope}
In certain regions of the AGN disk 
parameter space, the gravity-dominated 
radius of an embedded sBH 
can be sufficiently large. For case (iii), 
$r_{\text{rel}}$ reaches 
$4.8\times10^{14}\cm$, which prevents
the ZEBRA envelope outer boundary 
$\mathscr{R}$ from rapidly converging to 
$r_{\text{rel}}$. This occurs 
because both the sBH and the envelope gain 
mass during the accretion process, 
causing 
$\mathscr{R}$ and $r_{\text{rel}}$
to increase simultaneously.
As shown in Figure \ref{Fig:GI}, when 
the sBH-envelope system evolves to the 
state $\mathscr{R}=r_{\text{rel}}$, both 
radii have reached $3.7\times10^{15}\cm$,
far exceeding their initial values. 
Since $r_{\text{rel}}=r_{\text{Hill}}
\propto m^{1/3}$, the sBH has 
correspondingly grown from its 
initial $10 M_\odot$ to an extremely massive 
object of $4724 M_\odot$, qualifying it as
an IMBH.
Meanwhile, as hyper-Eddington mass
capture continuous, the BH sustains
a prolonged hyper-Eddington accretion
state, retaining an accretion rate 
of $6028\dot{M}_{\text{Edd}}$ when 
$\mathscr{R}=r_{\text{rel}}$ at
$1.0\times10^{12}\s$.

However, during the evolution of the 
sBH-envelope system, the envelope mass 
$\mathscr{M}$ can approach and even exceed 
the sBH mass $m$. When this mass inversion
occurs, the self-gravity of the envelope 
becomes dynamically important and 
promotes additional angular momentum 
loss from the system \citep{Begelman17}. 
We propose that GI develops in the massive 
envelope\footnote{We can adopt the Toorme 
parameter, $Q_T=\Omega v/\pi G \Sigma$, as
a criteria for the gravitationally unstable
of the envelope \citep{Toomre64}. Since the 
sound speed of the envelope can be approximately 
written as $v\sim \Omega r$, and the surface 
density can be written as $\Sigma \sim\rho r$,
the Toorme parameter is 
rewritten as $Q_T=\Omega^2/ \pi G \rho=
a m/\pi \rho r^3 \sim m/\mathscr{M}$. 
Therefore, when the envelope mass exceeds 
the sBH mass, the condition $Q_T<1$ leads to 
the development of GI.}. 
GI generates nonaxisymmetric 
gravito-turbulence or triggers gravitational 
fragmentation \citep{ChenYX231}, 
exerting a strong gravitational torque 
on the envelope that efficiently 
transports angular momentum outward
\citep[e.g.,][]{Kratter16} and 
ejects it beyond the outer boundary.

As shown in the inset of the first panel 
of Figure \ref{Fig:GI}, an inequality 
$\mathscr{M}>m$ holds from $6.0\times10^8\s$
to $2.5\times10^9\s$. During this epoch,
we assume that GI act to prevent 
unlimited growth of the envelope mass. 
Once the system reaches
$\mathscr{M}=m$, although ambient gas 
continues to be captured and flows 
into the envelope, GI-induced fragmentation 
or convection between the envelope and 
the inflowing gas would removes the excess mass, 
keeping the envelope mass tied to the sBH 
mass and the envelope marginally stable.
Meanwhile, GI significantly accelerates 
the outward transport of angular momentum 
within the envelope, 
leading to a higher accumulation of angular 
momentum in the outer regions and thereby 
increasing the local specific angular 
momentum.

The GI-induced mass limitation and 
increase in envelope specific angular momentum 
further significantly affect the
accretion onto the sBH. 
The red-colored type of lines in 
Figure \ref{Fig:GI} displays
the evolution of an sBH-envelope system
with GI taken into account. 
When $\mathscr{M}=m$, we adopt three 
prescriptions: (1) $\dot{\mathscr{M}}=\dot{m}_{\text{acc}}$ 
and $\dot{\mathscr{L}}=
\dot{L}_{\rm {cap}}$ (red, used in the following 
sections when GI develops in the envelope);
(2) $\dot{\mathscr{M}}=3\dot{m}_{\text{acc}}$ 
and $\dot{\mathscr{L}}=
3\dot{m}_{\text{acc}}v_{\rm{rel}}
(r_{\rm{rel}} ) r_{\rm{rel}}$ (light red),
and (3) $\dot{\mathscr{M}}=0$ and 
$\dot{\mathscr{L}}=
\dot{m}_{\text{acc}}v_{\rm{rel}}
(r_{\rm{rel}} ) r_{\rm{rel}}$ (dark red),
to mimic the GI effect.
These setups adopt the ZEBRA solution
to describe the envelope as a whole, 
ensuring that the envelope mass tracks 
or remains smaller than the sBH mass,
while neglecting the 
detailed redistribution of angular 
momentum within the envelope; a
large angular momentum increase rate is
used to mimic the increase in specific 
angular momentum of the envelope. 
Note that these 
calculations are a qualitative analysis 
illustrating the evolutionary trend of 
the system. Nevertheless, the similar 
trend reflects a generic GI-induced sBH 
evolution.

The insets 
in the second and third panels of Figure 
\ref{Fig:GI} show the rapid evolution 
epoch of case (1). 
Without modeling the detailed onset and 
growth of GI, the envelope nevertheless 
evolves rapidly toward a critical stable 
state. Owing to GI-induced mass removal 
and efficient angular momentum 
redistribution, the specific angular 
momentum of the ZEBRA envelope increases 
rapidly, which in turn drives a sharp 
decline in $q$ and a corresponding drop 
in $\dot{m}_{\rm{acc}}$. Consistent with 
the self-regulated cycle discussed 
earlier, the sBH-envelope system then 
enters a phase of secular evolution, 
modulated by convective exchange 
between the envelope and the ambient 
inflow. In this phase, the reduction 
in the sBH accretion rate
is driven by the GI-induced rise in
envelope specific angular momentum, 
and the envelope radius $\mathscr{R}$
remains smaller than the sBH 
gravity-dominated radius. 
As a consequence, the average sBH mass 
accretion rate stays at 
$\sim10\dot{M}_{\text{Edd}}$, resulting
in slow mass growth rather than a
runaway evolution into the IMBH regime.
In cases (2) and (3), the more gradual
rise in envelope specific angular 
momentum leads to a gentler decline in 
the sBH accretion rate. Even so, 
the sBH mass growth remains far from 
the runaway regime.

\section{Evolution of an AGN Disk-embedded sBH}
\label{Sec4}
\begin{figure*}
	\begin{center}
		\includegraphics[width=0.99\textwidth]{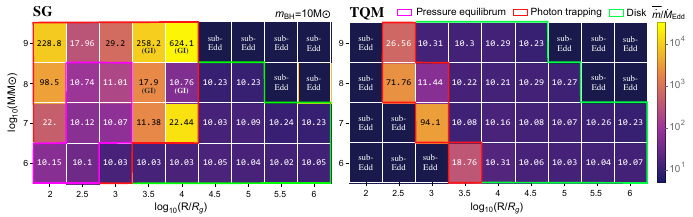}
	\end{center}
	\caption{Mass growth of a $10 M_\odot$ seed sBH 
		embedded in an AGN disk over the local evolution. 
		The left and right panels correspond to the SG 
		and TQM disk model, respectively. Each grid cell 
		reports the final sBH mass (in $M_\odot$) achieved
		after the growth duration 
		$t_{\rm{g}}=\text{min}\{t_{\rm{mig}},1\,\text{Myr}\}$, 
		with the color bar indicating the corresponding 
		time-averaged accretion rate, $\Delta m/t_{\rm{g}}$
		(in $\dot{M}_{\text{Edd}}$). Magenta-outlined 
		regions denote envelope accretion under the 
		pressure-equilibrium outer boundary condition, 
		while red-outlined regions denote envelope accretion 
		under the photon-trapping outer boundary condition. 
		Green regions indicate disk-mode accretion, where 
		the sBH accretion rate is computed following the 
		model of \citet{ChenK23} with a disk inflow mass 
		rate decreasing power-law index $s=0.8$.
		Regions labeled 'sub-Edd' mark where radiation feedback 
		halts hyper-Eddington accretion, resulting in a 
		sub-Eddington time-averaged accretion rate. Regions 
		labeled 'GI' indicate cases where the sBH-envelope 
		system develops GI during the 
		evolution. The values in each cell show the final sBH 
		mass, and the color intensity reflects the average 
		accretion rate.}
	\label{Fig:m}
\end{figure*}

\begin{figure*}
	\begin{center}
		\includegraphics[width=0.99\textwidth]{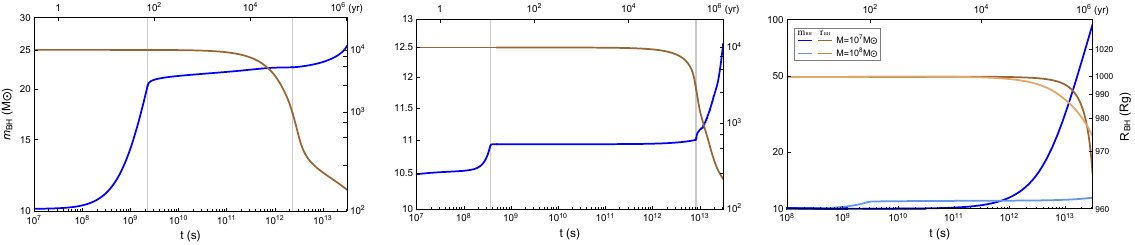}
	\end{center}
	\caption{Mass growth and radial migration of an 
	sBH under the envelope-accretion mode. 
	The left and middle panels show the evolution
	for a $10 M_\odot$ sBH initially embedded at a 
	radial distance $10^4 R_{g}$ in an SG AGN disk 
	around SMBHs of mass $10^7 M_\odot$ and 
	$10^8 M_\odot$, respectively. The right panel 
	shows the evolution of a $10 M_\odot$ sBH 
	initially embedded at $R=10^3 R_{g}$ in a TQM 
	AGN disk around SMBHs of $10^7 M_\odot$ and 
	$10^8 M_\odot$. In all panels,
	the blue and brown lines trace the sBH mass 
	and its radial distance from the SMBH, 
	respectively. In the left panel, the 
	vertical gray lines mark, from left to right, 
	the times when
	$\mathscr{R}=r_{\text{rel}}$ and 
	$r_{\text{tr}}=r_{\text{rel}}$, respectively.
	In the middle panel, the three vertical gray 
	lines mark the times when $\mathscr{M}=m$,
	$\mathscr{R}=r_{\text{rel}}$ and 
	$r_{\text{tr}}=r_{\text{rel}}$, respectively. 
}
	\label{Fig:EVOr}
\end{figure*}

\subsection{Mass Growth of an sBH}
An sBH embedded in an AGN disk undergoes mass
growth via gas accretion. Depending on the 
specific angular momentum of the captured gas, 
the accretion flow settles into either a 
circum-sBH envelope or a circum-sBH disk.
Concurrently, gravitational torque exerted 
by the interaction between the sBH and the 
large-scale AGN disk gas drives the orbital 
migration of the sBH \citep[e.g.,][]{Ward97}. 
The migration timescale is given by 
\citep{Kanagawa18}
\begin{equation}
t_{\rm{mig}}= 
\frac{1+0.04K}{2 C_\text{I}}
\left(\frac{m}{M}\right)^{-1}\left(\frac{M}{\tilde{\Sigma}
	R^2}\right)
\left(\frac{H}{R}\right)^{2}\Omega_{\rm K}^{-1} ,
\end{equation}
where $K=(m/M)^2(H/R)^{-5}\alpha^{-1}$, 
$\tilde{\Sigma}$ is the surface density of the 
AGN disk, and $C_\text{I}=-1.36-0.54\nabla_\Sigma
-0.5 \nabla_T$ incorporates the disk density and 
temperature gradients, with 
$\nabla_\Sigma=d \ln \tilde{\Sigma}/d \ln R$ 
and $\nabla_T=d \ln T/d \ln R$ 
\citep{Jimenez17,Grishin24}. 
To quantify the accretion-driven mass growth 
of the sBH, we adopt the framework developed 
in the preceding sections for envelope 
accretion and the model established in 
\cite{ChenK23} for disk accretion. The growth 
duration is set to the local evolution 
timescale 
$t_{\rm{g}}=\text{min}
\{t_{\rm{mig}},1\,\text{Myr}\}$
(with $R$ held constant), i.e.,
the smaller of the sBH migration timescale 
and a representative AGN lifetime. We
compute the final sBH mass after this
duration for a $10 M_\odot$ seed sBH 
across a broad parameter space of AGN disk.

Figure \ref{Fig:m} presents the mass growth
of the seed sBH $\Delta m$ over $t_{\rm{g}}$ in 
both the SG and TQM AGN disks, with the 
color bar indicating the corresponding 
time-averaged accretion rate
$\dot{m}_{\text{ave}}\equiv \Delta m/t_{\rm{g}}$. 
Significant sBH mass growth occurs 
exclusively in the envelope-accretion mode, 
where a hyper-Eddington accretion rate can
be sustained during the early evolutionary 
stages.

For the SG AGN disk, the circum-sBH envelope
evolves under two types of outer boundary 
conditions, from which several systematic 
trends emerge.
For a fixed AGN disk radius $R$, 
the sBH mass growth $\Delta m$ and 
the average sBH accretion rate 
$\dot{m}_{\text{ave}}$
increase monotonically with the SMBH 
mass $M$. This trend originates from the 
increase of the sBH gravity-dominated 
radius $r_{\text{rel}}$, which prolongs 
the hyper-Eddington phase:
the outer boundary $\mathscr{R}$ requires
more time to reach $r_{\text{rel}}$,
delaying the onset of the decline
in $\dot{m}_{\text{acc}}$ and the 
subsequent self-regulated evolution 
at a moderate accretion rate. 
GI in the envelope, 
however, can break this monotonic trend, 
as hyper-Eddington accretion is rapidly 
quenched at an early stage when 
$\mathscr{R}<r_{\text{rel}}$.
Meanwhile, a longer migration timescale 
$t_{\text{mig}}$ extends the accretion
duration, further promoting sBH mass growth.
For a fixed SMBH mass $M$, both $\Delta m$ 
and $\dot{m}_{\text{ave}}$ also increase 
monotonically with $R$, again attributable 
to the increase in $r_{\text{rel}}$. 
An exception to this trend appears in 
the inner regions of the AGN disk, where 
the sBH maintains a higher accretion rate 
during the late self-regulated evolution. 
In addition, $t_{\text{mig}}$ is larger in 
these inner regions, leading to a longer 
accretion duration and correspondingly 
greater sBH mass growth.
Consequently, while the resulting sBH mass 
growth and average accretion rate from 
pressure-equilibrium envelope accretion 
are generally smaller than those from 
photon-trapping boundary accretion, this 
difference arises not from intrinsic 
model discrepancies but rather from 
the underlying AGN disk parameters.

Overall, although the sBH undergoes 
hyper-Eddington accretion during the early 
envelope evolution, 
the time-averaged mass accretion rate is
not extremely high, typically ranging
from tens to thousands of 
$\dot{M}_{\text{Edd}}$. While values
can reach $O(10^4)\,\dot{M}_{\text{Edd}}$,
(e.g., at $10^4 R_{g}$ in a disk around
a $10^7 M_\odot$ SMBH), the short
migration timescale limits the total 
accreted mass. Only when the SMBH mass 
is sufficiently large—and hence the 
migration timescale correspondingly 
longer—can the sBH achieve more 
substantial mass growth.

In the outer regions of AGN disks,
where $r_{\text{tr}}<r_{\text{cir}}$, 
the captured gas forms a 
circum-sBH disk despite the mass 
capture rate is hyper-Eddington.
\cite{ChenK23} proposed that the 
inner region of such a disk, 
at radii $r<r_{\text{tr}}$, 
evolves into an inflow–outflow 
stage \citep{Begelman12}.
The powerful outflow launched from the
circum-sBH disk can excavate a large-scale
low-density cavity within the AGN disk, 
choking hyper-Eddington accretion onto 
the sBH. Accounting for the cyclic 
formation and refilling of the 
cavity, hyper-Eddington accretion
becomes intermittent with a 
very small duty cycle, resulting in a
low time-averaged accretion rate onto 
the sBH of only tens of 
$\dot{M}_{\text{Edd}}$.
It is also possible that the 
outflow from the supercritical disk 
directly limits the BH accretion rate 
being only a few times 
$\dot{M}_{\text{Edd}}$ \citep{Fragile25}.
Consequently, sBH mass growth is 
negligible within the 
migration timescale in these 
disk-mode accretion regions. 

In both envelope- and disk-mode accretion, 
the emergent radiation at the outer 
boundary has luminosity $\sim L_{\text{Edd}}$. 
When the outward radiation momentum flux 
exceeds the inward inflow momentum flux, 
radiation feedback overwhelms the sBH 
gravity and halts the accretion flow
\citep{Johnson22}.
Regions satisfying $L_{\text{Edd}}/c>
\dot{M}_{\text{cap}} v_{\text{rel}}$ 
(labeled 'sub-Edd' in Figure 
\ref{Fig:m}) indicate that the radiation 
halt radius exceeds
the sBH gravity-dominated radius 
$r_{\text{rel}}$, preventing sustained 
hyper-Eddington accretion.
In these regions, the average mass accretion 
rate onto the sBH is sub-Eddington, and 
the induced mass growth is negligible.

Compared with the SG AGN disk, 
the TQM disk (right panel of Figure 
\ref{Fig:m}) exhibits lower gas density 
at a given radius, leading to a smaller 
mass capture rate for the sBH and 
consequently a generally smaller 
photon-trapping radius. As a result,
disk-mode accretion with 
$r_{\text{tr}}<r_{\text{cir}}$ 
dominates most of the parameter space,
while envelope accretion 
accounts for a relatively small 
proportion. For disk-mode accretion, 
the time-averaged accretion rate 
remains low, and the sBH accumulates
only a small amount of mass. In
the envelope-accretion mode, 
$\dot{m}_{\text{ave}}$ remains at a 
moderate level, ranging from tens to 
thousands of $\dot{M}_{\text{Edd}}$. 
However, the migration timescale in 
the TQM AGN disk is longer, 
allowing for more significant mass growth. 
Because the gas density in the inner 
TQM AGN disk is lower, the inflow 
momentum is weaker, enabling 
radiation feedback to quench hyper-Eddington 
accretion onto sBHs in these inner 
regions. In the outer regions, the 
accretion properties are similar to 
those in the SG disk.

Concretely, we investigate four cases 
of sBH evolution under the 
envelope-accretion model, with
radial migration included 
self-consistently. 
The migration rate is computed as 
$\dot{R}=R/t_{\rm{mig}}$,
and all physical quantities are 
evolved as functions of the 
instantaneous radius $R$. 

As shown in the left panel 
of Figure \ref{Fig:EVOr} (SG disk, 
$M=10^7 M_\odot$),
the relatively short migration 
timescale drives the sBH to
undergo significant inward radial migration.
Accordingly, the sBH experiences three
distinct accretion stages. First, an early 
hyper-Eddington phase is accompanied by 
rapid sBH mass growth. Second, after 
the envelope reaches 
$\mathscr{R}=r_{\text{rel}}$,
the accretion rate onto the sBH decrease,
and the sBH mass enters a slow-growth 
plateau. Third, as the sBH migrates inward,
its gravity-dominated radius continuously
contracts, leading to a transition from
$r_{\text{tr}}<r_{\text{rel}}$ to
to $r_{\text{tr}}>r_{\text{rel}}$. 
Correspondingly, the outer boundary 
condition of the circum-sBH envelope 
switches from the photon-trapping regime 
to the pressure-equilibrium regime. At
this stage, the system undergoes 
self-regulated evolution, and 
the sBH mass continuously grows with
a moderate time-averaged 
accretion rate. 

When GI develops
in the envelope (middle panel of Figure
\ref{Fig:EVOr}, SG disk, $M=10^8 M_\odot$), 
the early hyper-Eddington phase is 
terminated once $\mathscr{M}=m$, and the 
accretion rate onto the sBH is suppressed 
to a low value, forming a mass plateau.
As the evolution proceeds, the system 
sequentially crosses 
$\mathscr{R}=r_{\text{rel}}$ and 
$r_{\text{tr}}=r_{\text{rel}}$, 
eventually entering 
the self-regulated accretion stage, 
where the sBH sustains mass growth 
at a modest super-Eddington rate.

For the TQM AGN disk (right panel of 
Figure \ref{Fig:EVOr}), the migration
timescale of an embedded sBH is 
substantially longer. For instance, 
it reached $132\,\text{Myr}$ and 
$23\,\text{Myr}$ for a $10 M_\odot$ 
sBH located at $R=10^3 R_{g}$ in a 
disk hosting an SMBH with mass 
$10^7 M_\odot$ and $10^8 M_\odot$
, respectively. Consequently,
the radial evolution of the sBH is 
negligible, and the sBH
approximately undergoes local accretion.
The average mass accretion rates during 
the late self-regulated stage
are $3708 \dot{M}_{\text{Edd}}$ and 
$64 \dot{M}_{\text{Edd}}$ for the low-mass
and high-mass SMBH cases, respectively,
corresponding to significant sBH mass 
growth in the former and nearly no mass 
change in the latter.

\subsection{Intermediate-mass Black Holes}
AGN accretion disks are widely recognized 
as a plausible environment for the formation 
of IMBHs:
intermittently growth of a seed black hole
(BH) to hundreds or thousands of $M_\odot$ 
via frequent and repeated collisions 
and mergers with AGN disk-embedded objects 
\citep[e.g.,][]{McKernan12, 
Tagawa20, Xue25, Vaccaro26},
or sustained hyper-Eddington accretion 
drives the seed mass into the IMBH regime
\citep[e.g.,][]{Tagawa22, Tagawa262}.
Our ZEBRA envelope framework provides 
a physically self-consistent realization 
of the latter scenario, demonstrating that 
an sBH can indeed undergo rapid mass growth 
and evolve into an IMBH.

For the SG AGN disk, IMBH formation 
is most favorable
in the inner and intermediate regions
of AGN disks surrounding an extreme 
SMBH ($M>10^8M_\odot$). 
As shown in the left panel of 
Figure \ref{Fig:m}, a $10 M_\odot$ 
seed sBH, embedded at radii 
$10^{3.5} R_{g}$ and $10^4 R_{g}$
in an AGN disk hosting a 
$10^9 M_\odot$ SMBH 
grows to $258.2M_\odot$ and 
$624.1M_\odot$, respectively, 
which fall into 
the mass range of an IMBH. Notably, 
in both cases, GI develops in the 
circum-BH envelope. However,  
differing from case (iii), for 
a $10^9 M_\odot$ SMBH, 
the gap-opening effect induced by
an embedded black hole is negligible 
even when the BH grows to an
intermediate mass, allowing 
the mass capture rate of the seed 
BH to increase rapidly with its 
mass as $\dot{M}_{\rm{BHL}}\propto m^2$.
This positive feedback loop—where 
faster mass growth further increases 
the capture rate—enables the seed BH 
to sustain hyper-Eddington accretion 
over a prolonged epoch before GI can 
effectively throttle the inflow.
As a result, the BH can attain IMBH 
masses well before the envelope 
becomes gravitationally unstable. 
In addition, an sBH at $R=10^2 R_{g}$ 
for both $10^8 M_\odot$ and 
$10^9 M_\odot$ hosts
can grow into an IMBH, where the 
time-averaged accretion rate of the 
BH reaches thousands of 
$\dot{M}_{\text{Edd}}$, yielding 
substantial mass growth.

For the TQM AGN disk, a seed sBH
can grow into an IMBH in the 
intermediate regions of AGN 
disks around a modest
SMBH ($M=10^7-10^8M_\odot$),
due to the moderate hyper-Eddington
accretion rate and a long migration 
timescale. For example, as shown in the 
right panel of Figure \ref{Fig:m}, at 
the grid cells corresponding to
$(10^8 M_\odot,10^{2.5} R_{g})$ and 
$(10^7 M_\odot,10^3 R_{g})$, the 
seed sBH can reach masses of 
$71.76M_\odot$ and $94.1M_\odot$, 
respectively, within 
$1 \text{Myr}$, and will further grow into
an IMBH given a longer growth duration.

The key difference between the SG and 
TQM disk model lies in dominant mechanism 
of angular momentum transport, which
is local viscosity and global torques, 
respectively. The resulting 
disk structures in the inner and intermediate
regions differ significantly. 
Searching for IMBH in AGN via multiple 
messengers is not only intrinsically
important but also holds the potential 
to identify which model provides a more 
accurate description of AGN disk. 
Observations of low-frequency gravitational 
wave (GW) from SMBH-IMBH binaries by
future GW observatories, such as LISA 
\citep{Amaro-Seoane17}, TianQin \citep{Luo16}
and Taiji \citep{Ruan20}, can confirm the 
existence of IMBHs in the inner regions of 
AGN disks, which favors the SG model. 
Conversely, an IMBH in the intermediate 
region of an AGN disk surrounding a 
moderate-mass SMBH
can open a deep gap with its strong 
gravitational torque, producing a distinct 
dip or break in the multicolor blackbody 
spectral energy distribution of the AGN 
disk, as the radiative contribution from 
the missing annulus is effectively 
suppressed \citep{Gultekin12,McKernan14}. 
Such a feature, if observed, would support 
the TQM model; although, repeated binary black
hole mergers in SG-type AGN disks can produce
IMBH with mass of hundreds of $M_\odot$ in
this region, reducing the reliability of this 
EM diagnostic criterion.

\subsection{Jet and Electromagnetic Signatures}
A jet is predicted to be a potential outcome
within the ZEBRA envelope \citep{Coughlin14}:
the fluctuation of envelope flux around 
the sBH releases energy, which escapes from
the low-density funnel region 
\citep{Tuna26,Lam26},
driving the formation of a highly energetic 
jet. Given the hyper-Eddington property 
of the envelope and the magnetization 
of the AGN disk, jet launching can occur
either driven by extremely powerful
radiation pressure in the funnel region
\citep[e.g.,][]{Sadowski15, Coughlin20},
or via the Blandford–Znajek (BZ) mechanism 
\citep{BZ77}, which relies on the 
accretion-induced accumulation 
of magnetic fields around sBH
\citep[e.g.,][]{Curd23, Kwan23, Kaaz232, 
Joshi25, Kim25}.
Although the specific jet production 
mechanism remains undetermined, jet power,
quantified as $L_j = \epsilon\dot{m}_{\rm{acc}}c^2$,
can serve as a unified characteristic 
metric, where $\epsilon$ varies across 
different jet production mechanisms.

The accretion rate of sBH is 
hyper-Eddington during the early 
envelope-evolution 
stage, resulting in transient jet
luminosity that can outshine the 
bolometric luminosity of the 
underlying AGN disk. For instance, 
adopting $\epsilon=0.1$, the
peak jet luminosity reaches
$4.7\times 10^{45}\ergs$ for case
(i) and $8.1\times 10^{44}\ergs$ 
for case (ii), respectively.
Such powerful jets, upon interaction 
with the ambient AGN gas, are 
expected to
produce multiwavelength EM signals
\citep{ChenK26}. In addition, 
at the AGN disk location satisfying
$H>r_{\text{rel}}$, the funnel
region of the envelope cannot be 
cleared when gas initially located 
$r_{\text{rel}}$ away from the sBH
accretes onto the sBH to launch a 
powerful jet. Instead, the region 
is filled with dense AGN disk gas.  
Interactions between the jet and the 
AGN disk form a cocoon structure,
which subsequently produces thermal 
emission during its expansion and 
cooling \citep{ChenK25}. 
Furthermore, the jet launched by the 
sBH-envelope system may mimic the 
SMBH-launched jet and can
act as the jet component required 
for the radio-loud AGN.

However, the persistence and 
detectability of these EM 
counterparts are critically 
dependent on several factors. 
A primary limitation is the 
evolution of the BH spin, 
which governs the maximum 
achievable efficiency for 
BZ-type jets. Through 
accretion, an sBH can gain 
angular momentum $J$.
The dimensionless spin 
parameter of a BH,
$a = c J / G m^2$, evolves
following the sBH mass growth:
\citep[e.g.,][]{King06, ChenYX232}
\begin{equation}
a(m) = \frac{1}{3} r_{\text{isco}}^{1/2} 
\frac{m_0}{m} \left[ 4 - \left( 3 r_{\text{isco},0} 
\left( \frac{m_0}{m} \right)^2 - 2 \right)^{1/2} \right],
\end{equation}
where $r_{\text{isco}}$ is the radius
of the innermost stable circular orbit
normalized by the sBH gravity 
radius, and $m_0$ is the initial BH 
mass before accretion. 
For an sBH with negligible
spin $a=0$ in case (i), accretion 
spins it up to a modest value
$a=0.2$, inherently restricting the 
formation of powerful jet. 

Furthermore, the duty cycle of the 
jet-active phase is extremely limited. 
The most luminous jets are exclusively 
launched during the brief early 
hyper-Eddington stage when the ZEBRA 
envelope is still expanding. Once the 
envelope reaches $\mathscr{R}=r_{\rm{rel}}$, 
the accretion rate onto the sBH decreases 
to a moderate level. Consequently, the jet 
power drastically diminishes for the majority 
of the sBH's lifetime within the AGN disk. 
This short duty cycle, combined with the 
observational challenges of distinguishing 
such transient events from the brighter AGN
background, implies that the detection rate 
of these jet-associated EM flares is 
inherently low.

Overall, the sBH-envelope system can 
launch powerful jet and
produce observable EM signals. However, 
the detectability of these signals is 
contingent on AGN disk parameters, 
sBH mass and spin, the radial 
location of sBH, and the evolutionary 
stage of envelope. 
In a forthcoming work, we will 
explicitly predict the rates and 
spectral characteristics of these EM 
transients, via comprehensive 
population-level synthesis of sBH 
accretion in AGN disks.

\section{Summary and Discussion}
\label{Sec5}
In this study, we have systematically investigated
low-angular-momentum envelope accretion onto 
stellar-mass black holes embedded in AGN disks, 
employing the ZEBRA (ZEro-BeRnoulli Accretion) 
formalism \citep{Coughlin14}. We identify 
three representative evolutionary phases 
for the ZEBRA envelope: an early hyper-Eddington
stage that enables rapid sBH mass growth, a 
subsequent phase in which the envelope outer 
boundary is maintained at the sBH's sphere of 
influence via outflow while the accretion rate 
declines secularly, and a late self-regulated 
stage characterized by moderate accretion with 
alternating inflow and outflow at the outer 
boundary. We find that the mass growth and 
evolution of the sBH depend sensitively on the 
AGN structure and the sBH's location, with 
the accretion mode—envelope-mode versus 
disk-mode—determined by the specific angular 
momentum of the captured ambient gas. In most 
of the AGN disk parameter space, 
the time-averaged accretion rate onto the sBH 
is moderate and substantially below the
hyper-Eddington capture rate,
resulting in modest or negligible mass growth.
However, the envelope-accretion channel offers 
a viable pathway to IMBH formation, which may 
be probed by future low-frequency GW detectors 
and high-precision observations of AGN disk 
EM radiation. Furthermore, the sBH-envelope 
system can launch powerful jets 
during the early hyper-Eddington phase,
potentially giving rise to observable 
EM transients. Importantly,
our analysis demonstrates that sBHs
embedded in the inner regions of AGN disks
are surrounded by a long-lived gaseous 
envelope, precisely the accretion-modified star
envisioned by \cite{Wang21},
with its mass remaining below or approaching 
that of the central sBH.

Several limitations of our model warrant 
discussion. First, the self-regulated 
envelope evolution with a fixed outer
boundary relies on our assumption of a steady
outflow at this boundary, and on the validity 
of the ZEBRA self-similar solution around 
the sBH's sphere of influence where external 
environmental effects become important;
this treatment requires verification through 
numerical simulations, and the detailed 
outflow properties remain uncertain. Second, 
our treatment of GI
is qualitative: we assume that once
the envelope mass $\mathscr{M}$ exceeds the 
sBH mass $m$, GI efficiently redistributes 
angular momentum and maintains 
$\mathscr{M} \simeq m$, but we do not model
its nonlinear growth and saturation. 
The assumed rapid increase in envelope 
specific angular momentum 
during GI also requires validation 
through simulations; this is particularly 
relevant for assessing whether GI effectively 
quenches hyper-Eddington accretion or merely 
modulates it, a key factor in determining 
the final IMBH mass. Additionally, the ZEBRA 
self-similar solution may be modified by 
outward expansion 
\citep{Eyles-Ferris22,Price24}, and
binary encounter and interaction in AGN disks
may disrupt the envelope 
\citep[e.g.,][]{Whitehead25}, altering the 
long-term accretion evolution of the sBH.
Furthermore, the jet or outflow from the 
sBH-envelope system may excavate a 
low-density cavity, leading to intermittent
accretion with a small duty cycle 
\citep{Tagawa22}, an effect that could also
alter the envelope evolution through jet
feedback. These uncertainties underscore the 
need for numerical simulations to test the 
key assumptions of our evolutionary model.
Despite these caveats, our study provides 
a physically motivated framework for 
understanding low-angular-momentum envelope 
accretion in AGN disks.

\section{Acknowledgments}
We would like to thank the referee for providing valuable comments and helpful suggestions. This work was supported by the National Natural Science Foundation of China (grant No. 12393812, 12650003 and 12603081), and the Strategic Priority Research Program of the Chinese Academy of Sciences (grant NO. XDB0550300).

\begin{appendix}
\section{Parameter Dependence of the sBH-envelope System}
\label{App}
As shown in Equation \eqref{macc}, 
the sBH mass accretion rate 
\(\dot{m}_{\text{acc}}\) depends directly
on two free parameters \(\delta\) and 
\(r_0\), which parameterize the breakdown 
of the ZEBRA model near the central sBH, 
where the self-similar solution, containing 
no poloidal or radial velocity, fails and 
accretion proceeds. On the one hand, since 
this process occurs where relativistic effects 
becomes important \citep{Coughlin14}, 
we adopt \(r_0=10r_g\) as a fiducial value. 
On the other hand, \(\delta\) is highly 
uncertain. As a reference, for a viscous 
super-Eddington accretion disk, the radial 
velocity is
\(v_r/\sqrt{G m /r} \sim \alpha h_d^2 \sim O(10^{-1})\), 
where \(\alpha\) is the viscosity parameter and 
\(h_d\) is the disk aspect ratio \citep{Kato08};
this motivates our fiducial choice of 
\(\delta=0.05\).

\begin{figure*}
	\begin{center}
		\includegraphics[width=0.9\textwidth]{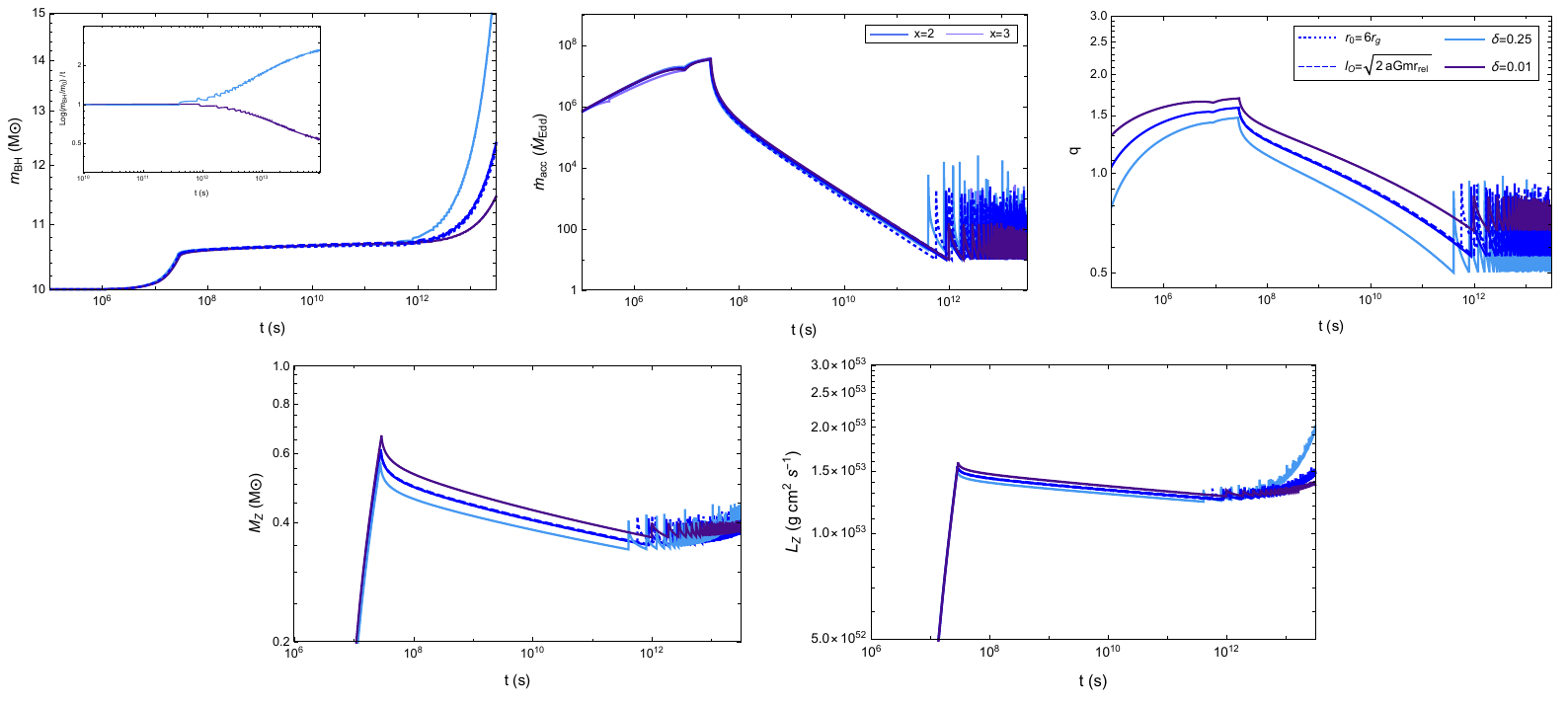}
	\end{center}
	\caption{Parameter dependence of the sBH-envelope system. 
	The blue line in each panel shows the fiducial case from 
	Figure \ref{Fig:PE}, with \(\delta=0.05\), \(r_0=10r_g\),
	and \(x=2.5\). 
	The other line styles correspond to variations in the
	free parameters:
	\(\delta=0.01\) and \(0.25\), \(r_0=6r_g\), and 
	an outflow with a larger specific angular momentum of
	$\sqrt{2 a G m r_{\text{rel}}}$. In the 
	\(\dot{m}_{\text{acc}}\) panel, two additional cases
	with \(x=2\) and \(3\) are shown.
	}
	\label{Fig:app}
\end{figure*}

We vary \(\delta\) and \(r_0\) to 
explore their impact. As shown in Figure 
\ref{Fig:app} for \(\delta=0.25, 0.05\),
and \(0.01\) cases, \(\dot{m}_{\text{acc}}\) is 
not directly proportional to \(\delta\); 
it is also determined by the envelope 
density \(\rho_0\). Consequently, the coevolution
of the sBH and the ZEBRA envelope 
leads to only minor differences
in the sBH mass and accretion rate 
during the early evolution stage. 
While a larger \(\delta\) indeed leads to 
a higher \(\dot{m}_{\text{acc}}\), this 
effect becomes significant mainly during 
the long-term self-regulated evolution stage;
the cumulative mass growth then results in a 
derivation of sBH mass over long periods. Even
in this stage, the envelope structure still
significantly affects the sBH accretion.

To quantify the impact of \(\delta\) 
on accretion, we define a variable
\begin{equation}
\dot{m}_{\text{ave}}\equiv \frac{\log(m/m_{0})}{t}
\end{equation}
to characterize the average accretion rate,
which follows from integrating
\(\rm{d}m/\rm{d}t= \dot{m}_{\text{acc}}\) under 
the simplification
\(\dot{m}_{\text{acc}} \propto \dot{M}_{\text{Edd}}
\propto m\); in this case, 
\(\dot{m}_{\text{ave}}\) is 
proportional to the constant 
\(\dot{M}_{\text{Edd}}/m\). 
We find that the variation in \(\dot{m}_{\text{ave}}\) 
is much smaller than the factor by which \(\delta\)
is varied, as shown in the sub-panel of the
\(m_{\text{BH}}\) panel in Figure \ref{Fig:app}. 
Consequently, varying \(\delta\) does not lead to 
a proportional change in \(\dot{m}_{\text{acc}}\), 
but rather has a more modest impact. 
In contrast, \(r_0\) has almost no impact on the 
evolution of the sBH-envelope system, as 
illustrated by the \(r_0=6r_g\) case 
in Figure \ref{Fig:app}.

To model the envelope evolution after 
it reaches \(\mathscr{R}=r_{\text{rel}}\), we 
have assumed that an outflow escapes from the 
envelope outer boundary, carrying away angular 
momentum and mass so as to maintain the envelope
at the sBH gravity-dominated sphere. For the 
specific angular momentum of this outflow, we 
adopt the local value of the envelope at 
its outer boundary,
$\sqrt{a G m r_{\text{rel}}}$. To test 
the validity of this choice, we vary the 
outflow specific angular momentum. 
As shown in Figure \ref{Fig:app}, a
larger value of 
$\sqrt{2 a G m r_{\text{rel}}}$ only 
slightly changes the overall evolution of 
the sBH-envelope system.
We further consider $\sqrt{0.2 a G m r_{\text{rel}}}$,
$\sqrt{0.5 a G m r_{\text{rel}}}$, and 
Keplerian values $\sqrt{ G m r_{\text{rel}}}$
and $\sqrt{2 G m r_{\text{rel}}}$, finding
that all these sets have little impact on 
the system evolution, which are not
shown in Figure \ref{Fig:app} for clarity.

In Section \ref{PE}, we adopt 
a power-law radial pressure profile for 
the inflowing gas when applying the 
pressure equilibrium outer boundary condition 
to model the ZEBRA envelope. Assuming
a free-fall gas, the density and 
radial velocity approximately follow 
\(r^{-3/2}\) and \(r^{-1/2}\), respectively,
leading to 
\(P\propto r^{-5/2}\), i.e., \(x=2.5\). 
Here, we explore 
the impact of this power-law index \(x\) on the 
sBH-envelope evolution by adopting 
\(x=2\) and \(3\). As shown in the 
\(\dot{m}_{\text{acc}}\) panel of Figure 
\ref{Fig:app}, varying \(x\) only slightly 
affects the early evolution of the system. 
Once the envelope reaches
\(\mathscr{R}=r_{\text{rel}}\), the pressure 	
equilibrium is directly determined by 
\(P_{\text{rel}}\), which is independent of 
\(x\). For clarity, the cases with
\(x=2\) and \(3\) are shown only in the 
\(\dot{m}_{\text{acc}}\) panel.

We have examined the dependence of the
sBH-envelope system on various free parameters 
under the pressure-equilibrium outer boundary
condition. Although we do not show the 
corresponding results for simplicity, we have
verified that the parameter dependence under 
the radiative-cooling outer boundary condition 
is similar.

\end{appendix}

\bibliographystyle{aasjournal}
\bibliography{agn_bhm}

@ARTICLE{Tagawa261,
       author = {{Tagawa}, Hiromichi and {Haiman}, Zolt{\'a}n and {Kimura}, Shigeo S. and {Yesuf}, Hassen M. and {Guo}, Hengxiao},
        title = "{Electromagnetic Flares from Compact-object Mergers in Active Galactic Nucleus Disks: Signatures and Predictions}",
      journal = {\apj},
         year = 2026,
        month = aug,
       volume = {1006},
       number = {2},
          eid = {121},
        pages = {121},
          doi = {10.3847/1538-4357/ae7d29},
archivePrefix = {arXiv},
       eprint = {2604.05020},
 primaryClass = {astro-ph.HE},
       adsurl = {https://ui.adsabs.harvard.edu/abs/2026ApJ..1006..121T}
}

@ARTICLE{He26,
       author = {{He}, Lei and {Zhu}, Liang-Gui and {Liu}, Zheng-Yan and {Niu}, Rui and {Wei}, Chao and {Gao}, Bing-Zhou and {Zhou}, Ming-Shen and {Liang}, Run-Duo and {Chen}, Ken and {Wang}, Jian-Min and {Jiang}, Ning and {Cai}, Zhen-Yi and {Jiang}, Ji-an and {Dai}, Zi-Gao and {Yuan}, Ye-Fei and {Li}, Jian and {Jha}, Saurabh W. and {Zhao}, Wen},
        title = "{Searching for Electromagnetic Counterpart Candidates to GW231123}",
      journal = {\apj},
         year = 2026,
        month = jul,
       volume = {1006},
       number = {1},
          eid = {31},
        pages = {31},
          doi = {10.3847/1538-4357/ae7a54},
archivePrefix = {arXiv},
       eprint = {2511.05144},
 primaryClass = {astro-ph.HE},
       adsurl = {https://ui.adsabs.harvard.edu/abs/2026ApJ..1006...31H}
}

@ARTICLE{Li26,
       author = {{Li}, Yin-Jie and {Wang}, Yuan-Zhu and {Tang}, Shao-Peng and {Fan}, Yi-Zhong},
        title = "{Aligned Hierarchical Black Hole Mergers in Active-Galactic-Nuclei Disks Revealed by GWTC-4}",
      journal = {\prl},
         year = 2026,
        month = jul,
       volume = {137},
       number = {2},
          eid = {021407},
        pages = {021407},
          doi = {10.1103/qyfv-wkv1},
archivePrefix = {arXiv},
       eprint = {2509.23897},
 primaryClass = {astro-ph.HE},
       adsurl = {https://ui.adsabs.harvard.edu/abs/2026PhRvL.137b1407L}
}

@ARTICLE{ChenK26,
       author = {{Chen}, Ken and {Dai}, Zi-Gao},
        title = "{Observational Properties of Nonthermal Emission from Relativistic Jets Escaping Active Galactic Nucleus Disks}",
      journal = {\apj},
         year = 2026,
        month = jun,
       volume = {1004},
       number = {1},
          eid = {95},
        pages = {95},
          doi = {10.3847/1538-4357/ae6b83},
archivePrefix = {arXiv},
       eprint = {2605.10557},
 primaryClass = {astro-ph.HE},
       adsurl = {https://ui.adsabs.harvard.edu/abs/2026ApJ..1004...95C}
}

@ARTICLE{Tuna26,
       author = {{Tuna}, Semih and {Metzger}, Brian D. and {Jiang}, Yan-fei and {Antoni}, Andrea},
        title = "{Super-Eddington Chimneys: On the Cooling Evolution of Tidal Disruption Event Envelopes}",
      journal = {\apj},
         year = 2026,
        month = jun,
       volume = {1004},
       number = {1},
          eid = {7},
        pages = {7},
          doi = {10.3847/1538-4357/ae5f68},
archivePrefix = {arXiv},
       eprint = {2512.14810},
 primaryClass = {astro-ph.HE},
       adsurl = {https://ui.adsabs.harvard.edu/abs/2026ApJ..1004....7T}
}

@ARTICLE{Vaccaro26,
       author = {{Vaccaro}, Maria Paola and {Mapelli}, Michela and {Trani}, Alessandro Alberto and {Liu}, Boyuan},
        title = "{AGN-driven BBH mergers: Black hole populations and hierarchical growth across the AGN parameter space}",
      journal = {arXiv e-prints},
         year = 2026,
        month = jun,
          eid = {arXiv:2606.10823},
        pages = {arXiv:2606.10823},
          doi = {10.48550/arXiv.2606.10823},
archivePrefix = {arXiv},
       eprint = {2606.10823},
 primaryClass = {astro-ph.GA},
       adsurl = {https://ui.adsabs.harvard.edu/abs/2026arXiv260610823V}
}

@ARTICLE{Rozner26,
       author = {{Rozner}, Mor and {Rosselli-Calderon}, Alejandra and {Ramirez-Ruiz}, Enrico},
        title = "{Accretion-Driven Evolution of Compact-Object Populations in Gas-Rich Environments and the Origin of Massive Gravitational-Wave Sources}",
      journal = {arXiv e-prints},
         year = 2026,
        month = jun,
          eid = {arXiv:2606.28293},
        pages = {arXiv:2606.28293},
          doi = {10.48550/arXiv.2606.28293},
archivePrefix = {arXiv},
       eprint = {2606.28293},
 primaryClass = {astro-ph.HE},
       adsurl = {https://ui.adsabs.harvard.edu/abs/2026arXiv260628293R}
}

@ARTICLE{Lam26,
       author = {{Lam}, Alan Tsz Lok and {Shibata}, Masaru and {Hotokezaka}, Kenta and {Musolino}, Carlo},
        title = "{A formation scenario of black hole-envelope systems --viscous hydrodynamics simulation in general relativity--}",
      journal = {arXiv e-prints},
         year = 2026,
        month = may,
          eid = {arXiv:2605.24087},
        pages = {arXiv:2605.24087},
          doi = {10.48550/arXiv.2605.24087},
archivePrefix = {arXiv},
       eprint = {2605.24087},
 primaryClass = {astro-ph.HE},
       adsurl = {https://ui.adsabs.harvard.edu/abs/2026arXiv260524087L}
}

@ARTICLE{GWTC5,
       author = {{The LIGO Scientific Collaboration} and {the Virgo Collaboration} and {the KAGRA Collaboration} and {Abac}, A.~G. and {Abe}, A. and {Abouelfettouh}, I. and {Acernese}, F. and {Ackley}, K. and {Adam}, A. and {Adhicary}, S. and {Adhikari}, D. and {Adhikari}, R.~X. and {Adkins}, V.~K. and {Afroz}, S. and {Agapito}, A. and {Agarwal}, D. and {Agathos}, M. and {Aggarwal}, N. and {Aggarwal}, S. and {Aguiar}, O.~D. and {Ahrend}, I.-L. and {Aiello}, L. and {Ain}, A. and {Ajith}, P. and {Akutsu}, T. and {Albers}, L. and {Ali}, W. and {Al-Kershi}, S. and {Allene}, C. and {Allocca}, A. and {Al-Shammari}, S. and {Alvarez}, J.~A. and {Alvarez-Lopez}, S. and {Amar}, W. and {Amarasinghe}, O. and {Amato}, A. and {Amicucci}, F. and {Amra}, C. and {Anand}, A.~B. and {Anand}, C. and {Ananyeva}, A. and {Anderson}, S.~B. and {Anderson}, W.~G. and {Andia}, M. and {Ando}, M. and {Andrade-Oliveira}, F. and {Andr{\'e}s-Carcasona}, M. and {Andrey}, J.~L. and {Andri{\'c}}, T. and {Anglin}, J. and {Anna}, J. and {Antelis}, J.~M. and {Antier}, S. and {Antonini}, F. and {Aoki}, T. and {Aoumi}, M. and {Appavuravther}, E.~Z. and {Appelt}, E.~A. and {Appert}, S. and {Apple}, S.~K. and {Arai}, K. and {Araya}, A. and {Araya}, M.~C. and {Arca Sedda}, M. and {Arciprete}, F. and {Areeda}, J.~S. and {Aritomi}, N. and {Armato}, F. and {Armstrong}, S. and {Arnaud}, N. and {Arogeti}, M. and {Aronson}, S.~M. and {Ashton}, G. and {Aso}, Y. and {Asprea}, L. and {Assiduo}, M. and {Assis de Souza Melo}, S. and {Aston}, S.~M. and {Astone}, P. and {Aswathi}, P.~S. and {Attadio}, F. and {Aubin}, F. and {AultONeal}, K. and {Avallone}, G. and {Avdeev}, N. and {Avila}, E.~A. and {Babak}, S. and {Badger}, C. and {Bae}, S. and {Bagnasco}, S. and {Baimukhametova}, S. and {Baiotti}, L. and {Baka}, T. and {Baker}, K.~A. and {Baker}, T. and {Balbi}, G. and {Baldi}, G. and {Baldicchi}, N. and {Ball}, M. and {Ballardin}, G. and {Ballelli}, M. and {Ballmer}, S.~W. and {Banagiri}, S. and {Banerjee}, B. and {Bankar}, D. and {Baptiste}, T.~M. and {Baral}, P. and {Baratti}, M. and {Barayoga}, J.~C. and {Baric}, K. and {Barish}, B.~C. and {Barker}, D. and {Barman}, N. and {Barone}, F. and {Barr}, B. and {Barrios}, M. and {Barsotti}, L. and {Barsuglia}, M. and {Barta}, D. and {Barton}, M.~A. and {Bartos}, I. and {Basalaev}, A. and {Bassiri}, R. and {Basti}, A. and {Bawaj}, M. and {Bayley}, J.~C. and {Baylor}, A.~C. and {Baynard}, II, P.~A. and {Bazzan}, M. and {Bedakihale}, V.~M. and {Beirnaert}, F. and {Bejger}, M. and {Bell}, A.~S. and {Bellani}, C. and {Bellie}, D.~S. and {Beltran-Martinez}, D. and {Benedetti}, E. and {Benoit}, W. and {Bentara}, I. and {Ben Yaala}, M. and {Bera}, S. and {Bergamin}, F. and {Berger}, B.~K. and {Beroiz}, M. and {Berry}, C.~P.~L. and {Berry}, I. and {Bersanetti}, D. and {Bertheas}, T. and {Bertolini}, A. and {Betzwieser}, J. and {Beveridge}, D. and {Bevins}, N. and {Bezerra-Sobrinho}, J. and {Bhandare}, R. and {Bhatt}, R. and {Bhattacharjee}, A. and {Bhattacharjee}, D. and {Bhattacharyya}, S. and {Bhaumik}, S. and {Biancalana}, V. and {Bianchi}, F. and {Bilenko}, I.~A. and {Bilicki}, M. and {Billingsley}, G. and {Binetti}, A. and {Bini}, S. and {Biot}, S. and {Birnholtz}, O. and {Biscoveanu}, S. and {Bisht}, A. and {Bitossi}, M. and {Bizouard}, M.-A. and {Blaber}, S. and {Blackburn}, J.~K. and {Blagg}, L.~A. and {Blair}, C.~D. and {Blair}, D.~G. and {Bloch}, M. and {Bode}, N. and {Boettner}, N. and {Bogdan}, P. and {Boileau}, G. and {Boldrini}, M. and {Bolingbroke}, G.~N. and {Bonavena}, L.~D. and {Bonhomme}, V.~A. and {Bonilla}, E. and {Bonilla}, M.~S. and {Bonino}, A. and {Bonnand}, R. and {Borchers}, A. and {Borghi}, N. and {Boschi}, V. and {Bose}, S. and {Bossilkov}, V. and {Bothra}, Y. and {Boudon}, A. and {Boybeyi}, T.~D. and {Boyle}, M. and {Bozzi}, A.},
        title = "{GWTC-5.0: Population Properties of Merging Compact Binaries}",
      journal = {arXiv e-prints},
         year = 2026,
        month = may,
          eid = {arXiv:2605.27226},
        pages = {arXiv:2605.27226},
          doi = {10.48550/arXiv.2605.27226},
archivePrefix = {arXiv},
       eprint = {2605.27226},
 primaryClass = {astro-ph.HE},
       adsurl = {https://ui.adsabs.harvard.edu/abs/2026arXiv260527226T}
}

@ARTICLE{Bartos26,
       author = {{Bartos}, I. and {Haiman}, Z.},
        title = "{High-Spin BBH Subpopulation from AGN Accretion}",
      journal = {arXiv e-prints},
         year = 2026,
        month = may,
          eid = {arXiv:2605.09351},
        pages = {arXiv:2605.09351},
          doi = {10.48550/arXiv.2605.09351},
archivePrefix = {arXiv},
       eprint = {2605.09351},
 primaryClass = {astro-ph.HE},
       adsurl = {https://ui.adsabs.harvard.edu/abs/2026arXiv260509351B}
}

@ARTICLE{Tagawa262,
       author = {{Tagawa}, Hiromichi and {Haiman}, Zolt{\'a}n and {Kocsis}, Bence},
        title = "{Properties of black hole mergers in disks of active galactic nuclei}",
      journal = {arXiv e-prints},
         year = 2026,
        month = apr,
          eid = {arXiv:2604.25994},
        pages = {arXiv:2604.25994},
          doi = {10.48550/arXiv.2604.25994},
archivePrefix = {arXiv},
       eprint = {2604.25994},
 primaryClass = {astro-ph.HE},
       adsurl = {https://ui.adsabs.harvard.edu/abs/2026arXiv260425994T}
}

@ARTICLE{Begelman26,
       author = {{Begelman}, Mitchell C. and {Dexter}, Jason},
        title = "{Little Red Dots as Late-stage Quasi-stars}",
      journal = {\apj},
         year = 2026,
        month = jan,
       volume = {996},
       number = {1},
          eid = {48},
        pages = {48},
          doi = {10.3847/1538-4357/ae274a},
archivePrefix = {arXiv},
       eprint = {2507.09085},
 primaryClass = {astro-ph.GA},
       adsurl = {https://ui.adsabs.harvard.edu/abs/2026ApJ...996...48B}
}

@ARTICLE{Rowan252,
       author = {{Rowan}, Connar and {Whitehead}, Henry and {Kocsis}, Bence},
        title = "{Black hole merger rates in AGN: contribution from gas-captured binaries}",
      journal = {\mnras},
         year = 2025,
        month = dec,
       volume = {544},
       number = {4},
        pages = {4576-4589},
          doi = {10.1093/mnras/staf1896},
archivePrefix = {arXiv},
       eprint = {2412.12086},
 primaryClass = {astro-ph.HE},
       adsurl = {https://ui.adsabs.harvard.edu/abs/2025MNRAS.544.4576R}
}

@ARTICLE{Jiao25,
       author = {{Jiao}, Cheng-Liang and {Zhu}, Liying and {Zhao}, Er-gang and {Zhang}, Jia},
        title = "{Accretion rates of stellar-mass compact objects embedded in AGN discs}",
      journal = {\mnras},
         year = 2025,
        month = dec,
       volume = {544},
       number = {2},
        pages = {2024-2037},
          doi = {10.1093/mnras/staf1899},
archivePrefix = {arXiv},
       eprint = {2510.26111},
 primaryClass = {astro-ph.HE},
       adsurl = {https://ui.adsabs.harvard.edu/abs/2025MNRAS.544.2024J}
}

@ARTICLE{Kido25,
       author = {{Kido}, Daisaburo and {Ioka}, Kunihito and {Hotokezaka}, Kenta and {Inayoshi}, Kohei and {Irwin}, Christopher M.},
        title = "{Black hole envelopes in Little Red Dots}",
      journal = {\mnras},
         year = 2025,
        month = dec,
       volume = {544},
       number = {4},
        pages = {3407-3416},
          doi = {10.1093/mnras/staf1898},
archivePrefix = {arXiv},
       eprint = {2505.06965},
 primaryClass = {astro-ph.HE},
       adsurl = {https://ui.adsabs.harvard.edu/abs/2025MNRAS.544.3407K}
}

@ARTICLE{Joshi25,
       author = {{Joshi}, Raj Kishor and {Bhake}, Aryan and {Banerjee}, Biswajit and {Vaidya}, Bhargav and {Ruiz}, Milton and {Tsokaros}, Antonios and {Mignone}, Andrea and {Branchesi}, Marica and {Shukla}, Amit and {{\v{C}}emelji{\'c}}, Miljenko},
        title = "{Binary black holes in magnetized disks of active galactic nuclei}",
      journal = {\aap},
         year = 2025,
        month = nov,
       volume = {703},
          eid = {A304},
        pages = {A304},
          doi = {10.1051/0004-6361/202555874},
archivePrefix = {arXiv},
       eprint = {2509.16796},
 primaryClass = {astro-ph.HE},
       adsurl = {https://ui.adsabs.harvard.edu/abs/2025A&A...703A.304J}
}

@ARTICLE{Fragile25,
       author = {{Fragile}, P. Chris and {Middleton}, Matthew J. and {Bollimpalli}, Deepika A. and {Smith}, Zach},
        title = "{Long time-scale numerical simulations of large supercritical accretion discs}",
      journal = {\mnras},
         year = 2025,
        month = jul,
       volume = {540},
       number = {3},
        pages = {2820-2829},
          doi = {10.1093/mnras/staf890},
archivePrefix = {arXiv},
       eprint = {2505.08859},
 primaryClass = {astro-ph.HE},
       adsurl = {https://ui.adsabs.harvard.edu/abs/2025MNRAS.540.2820F}
}

@ARTICLE{Rowan251,
       author = {{Rowan}, Connar and {Whitehead}, Henry and {Fabj}, Gaia and {Kirkeberg}, Philip and {Pessah}, Martin E. and {Kocsis}, Bence},
        title = "{Hydrodynamic simulations of black hole evolution in AGN discs ─ I. Orbital alignment of highly inclined satellites}",
      journal = {\mnras},
         year = 2025,
        month = oct,
       volume = {543},
       number = {1},
        pages = {132-145},
          doi = {10.1093/mnras/staf1449},
archivePrefix = {arXiv},
       eprint = {2505.23739},
 primaryClass = {astro-ph.HE},
       adsurl = {https://ui.adsabs.harvard.edu/abs/2025MNRAS.543..132R}
}

@ARTICLE{Whitehead25,
       author = {{Whitehead}, Henry and {Rowan}, Connar and {Kocsis}, Bence},
        title = "{3D adiabatic simulations of binary black hole formation in AGN discs}",
      journal = {\mnras},
         year = 2025,
        month = sep,
       volume = {542},
       number = {2},
        pages = {1033-1055},
          doi = {10.1093/mnras/staf1271},
archivePrefix = {arXiv},
       eprint = {2502.14959},
 primaryClass = {astro-ph.HE},
       adsurl = {https://ui.adsabs.harvard.edu/abs/2025MNRAS.542.1033W}
}

@ARTICLE{Xue25,
       author = {{Xue}, LingQin and {Tagawa}, Hiromichi and {Haiman}, Zolt{\'a}n and {Bartos}, Imre},
        title = "{What determines the maximum mass of AGN-assisted black hole mergers?}",
      journal = {\prd},
         year = 2025,
        month = sep,
       volume = {112},
       number = {6},
          eid = {063034},
        pages = {063034},
          doi = {10.1103/5m1n-qh9v},
archivePrefix = {arXiv},
       eprint = {2504.19570},
 primaryClass = {astro-ph.HE},
       adsurl = {https://ui.adsabs.harvard.edu/abs/2025PhRvD.112f3034X}
}

@ARTICLE{Sagynbayeva25,
       author = {{Sagynbayeva}, Sabina and {Li}, Rixin and {Kuznetsova}, Aleksandra and {Zhu}, Zhaohuan and {Jiang}, Yan-Fei and {Armitage}, Philip J.},
        title = "{Circumplanetary Disks are Rare Around Planets at Large Orbital Radii: A Parameter Survey of Flow Morphology Around Giant Planets}",
      journal = {\apj},
         year = 2025,
        month = jul,
       volume = {987},
       number = {2},
          eid = {216},
        pages = {216},
          doi = {10.3847/1538-4357/add934},
archivePrefix = {arXiv},
       eprint = {2410.14896},
 primaryClass = {astro-ph.EP},
       adsurl = {https://ui.adsabs.harvard.edu/abs/2025ApJ...987..216S}
}

@ARTICLE{McKernan25,
       author = {{McKernan}, Barry and {Ford}, K.~E. Saavik and {Cook}, Harrison E. and {Delfavero}, Vera and {McPike}, Emily and {Nathaniel}, Kaila and {Postiglione}, Jake and {Ray}, Shawn and {O'Shaughnessy}, Richard},
        title = "{McFACTS I: Testing the LVK AGN Channel with Monte Carlo for AGN Channel Testing and Simulation (McFACTS)}",
      journal = {\apj},
         year = 2025,
        month = sep,
       volume = {990},
       number = {2},
          eid = {217},
        pages = {217},
          doi = {10.3847/1538-4357/adf114},
archivePrefix = {arXiv},
       eprint = {2410.16515},
 primaryClass = {astro-ph.HE},
       adsurl = {https://ui.adsabs.harvard.edu/abs/2025ApJ...990..217M}
}

@ARTICLE{ChenK25,
       author = {{Chen}, Ken and {Dai}, Zi-Gao},
        title = "{Observational Properties of Thermal Emission from Relativistic Jets Embedded in Active Galactic Nucleus Disks}",
      journal = {\apj},
         year = 2025,
        month = jul,
       volume = {987},
       number = {2},
          eid = {214},
        pages = {214},
          doi = {10.3847/1538-4357/addb48},
archivePrefix = {arXiv},
       eprint = {2505.16390},
 primaryClass = {astro-ph.HE},
       adsurl = {https://ui.adsabs.harvard.edu/abs/2025ApJ...987..214C}
}

@ARTICLE{Kim25,
       author = {{Kim}, Yoonsoo and {Most}, Elias R.},
        title = "{General relativistic magnetized Bondi-Hoyle-Lyttleton accretion with a spin-field misalignment: Jet nutation, polarity reversals, and Magnus drag}",
      journal = {\prd},
         year = 2025,
        month = apr,
       volume = {111},
       number = {8},
          eid = {083025},
        pages = {083025},
          doi = {10.1103/PhysRevD.111.083025},
archivePrefix = {arXiv},
       eprint = {2409.12359},
 primaryClass = {astro-ph.HE},
       adsurl = {https://ui.adsabs.harvard.edu/abs/2025PhRvD.111h3025K}
}

@ARTICLE{Cabrera24,
       author = {{Cabrera}, Tom{\'a}s and {Palmese}, Antonella and {Hu}, Lei and {O'Connor}, Brendan and {Ford}, K.~E. Saavik and {McKernan}, Barry and {Andreoni}, Igor and {Ahumada}, Tom{\'a}s and {Amsellem}, Ariel and {Busmann}, Malte and {Clark}, Peter and {Coughlin}, Michael W. and {Dadiani}, Ekaterine and {Diaz}, Veronica and {Graham}, Matthew J. and {Gruen}, Daniel and {Kunnumkai}, Keerthi and {Postiglione}, Jake and {Riffeser}, Arno and {Sommer}, Julian S. and {Valdes}, Francisco},
        title = "{Searching for electromagnetic emission in an AGN from the gravitational wave binary black hole merger candidate S230922g}",
      journal = {\prd},
         year = 2024,
        month = dec,
       volume = {110},
       number = {12},
          eid = {123029},
        pages = {123029},
          doi = {10.1103/PhysRevD.110.123029},
archivePrefix = {arXiv},
       eprint = {2407.10698},
 primaryClass = {astro-ph.HE},
       adsurl = {https://ui.adsabs.harvard.edu/abs/2024PhRvD.110l3029C}
}

@ARTICLE{Coughlin24,
       author = {{Coughlin}, Eric R. and {Begelman}, Mitchell C.},
        title = "{Quasi-stars as a Means of Rapid Black Hole Growth in the Early Universe}",
      journal = {\apj},
         year = 2024,
        month = aug,
       volume = {970},
       number = {2},
          eid = {158},
        pages = {158},
          doi = {10.3847/1538-4357/ad5723},
archivePrefix = {arXiv},
       eprint = {2405.00084},
 primaryClass = {astro-ph.GA},
       adsurl = {https://ui.adsabs.harvard.edu/abs/2024ApJ...970..158C}
}

@ARTICLE{Price24,
       author = {{Price}, Daniel J. and {Liptai}, David and {Mandel}, Ilya and {Shepherd}, Joanna and {Lodato}, Giuseppe and {Levin}, Yuri},
        title = "{Eddington Envelopes: The Fate of Stars on Parabolic Orbits Tidally Disrupted by Supermassive Black Holes}",
      journal = {\apjl},
         year = 2024,
        month = aug,
       volume = {971},
       number = {2},
          eid = {L46},
        pages = {L46},
          doi = {10.3847/2041-8213/ad6862},
archivePrefix = {arXiv},
       eprint = {2404.09381},
 primaryClass = {astro-ph.HE},
       adsurl = {https://ui.adsabs.harvard.edu/abs/2024ApJ...971L..46P}
}

@ARTICLE{Whitehead24,
       author = {{Whitehead}, Henry and {Rowan}, Connar and {Boekholt}, Tjarda and {Kocsis}, Bence},
        title = "{Gas assisted binary black hole formation in AGN discs}",
      journal = {\mnras},
         year = 2024,
        month = jul,
       volume = {531},
       number = {4},
        pages = {4656-4680},
          doi = {10.1093/mnras/stae1430},
archivePrefix = {arXiv},
       eprint = {2309.11561},
 primaryClass = {astro-ph.GA},
       adsurl = {https://ui.adsabs.harvard.edu/abs/2024MNRAS.531.4656W}
}

@ARTICLE{Gangardt24,
       author = {{Gangardt}, Daria and {Trani}, Alessandro Alberto and {Bonnerot}, Cl{\'e}ment and {Gerosa}, Davide},
        title = "{pAGN: the one-stop solution for AGN disc modelling}",
      journal = {\mnras},
         year = 2024,
        month = jun,
       volume = {530},
       number = {4},
        pages = {3689-3705},
          doi = {10.1093/mnras/stae1117},
archivePrefix = {arXiv},
       eprint = {2403.00060},
 primaryClass = {astro-ph.HE},
       adsurl = {https://ui.adsabs.harvard.edu/abs/2024MNRAS.530.3689G}
}

@ARTICLE{Grishin24,
       author = {{Grishin}, Evgeni and {Gilbaum}, Shmuel and {Stone}, Nicholas C.},
        title = "{The effect of thermal torques on AGN disc migration traps and gravitational wave populations}",
      journal = {\mnras},
         year = 2024,
        month = may,
       volume = {530},
       number = {2},
        pages = {2114-2132},
          doi = {10.1093/mnras/stae828},
archivePrefix = {arXiv},
       eprint = {2307.07546},
 primaryClass = {astro-ph.HE},
       adsurl = {https://ui.adsabs.harvard.edu/abs/2024MNRAS.530.2114G}
}

@ARTICLE{Vaccaro24,
       author = {{Vaccaro}, Maria Paola and {Mapelli}, Michela and {P{\'e}rigois}, Carole and {Barone}, Dario and {Artale}, Maria Celeste and {Dall'Amico}, Marco and {Iorio}, Giuliano and {Torniamenti}, Stefano},
        title = "{Impact of gas hardening on the population properties of hierarchical black hole mergers in active galactic nucleus disks}",
      journal = {\aap},
         year = 2024,
        month = may,
       volume = {685},
          eid = {A51},
        pages = {A51},
          doi = {10.1051/0004-6361/202348509},
archivePrefix = {arXiv},
       eprint = {2311.18548},
 primaryClass = {astro-ph.HE},
       adsurl = {https://ui.adsabs.harvard.edu/abs/2024A&A...685A..51V}
}

@ARTICLE{ChenK24,
       author = {{Chen}, Ken and {Dai}, Zi-Gao},
        title = "{Electromagnetic Counterparts Powered by Kicked Remnants of Black Hole Binary Mergers in AGN Disks}",
      journal = {\apj},
         year = 2024,
        month = feb,
       volume = {961},
       number = {2},
          eid = {206},
        pages = {206},
          doi = {10.3847/1538-4357/ad0dfd},
archivePrefix = {arXiv},
       eprint = {2311.10518},
 primaryClass = {astro-ph.HE},
       adsurl = {https://ui.adsabs.harvard.edu/abs/2024ApJ...961..206C}
}

@ARTICLE{Rodriguez-Ramirez24,
       author = {{Rodr{\'\i}guez-Ram{\'\i}rez}, J.~C. and {Bom}, C.~R. and {Fraga}, B. and {Nemmen}, R.},
        title = "{Optical emission model for Binary Black Hole merger remnants travelling through discs of Active Galactic Nuclei}",
      journal = {\mnras},
         year = 2024,
        month = jan,
       volume = {527},
       number = {3},
        pages = {6076-6089},
          doi = {10.1093/mnras/stad3575},
archivePrefix = {arXiv},
       eprint = {2304.10567},
 primaryClass = {astro-ph.HE},
       adsurl = {https://ui.adsabs.harvard.edu/abs/2024MNRAS.527.6076R}
}

@ARTICLE{Tagawa23,
       author = {{Tagawa}, Hiromichi and {Kimura}, Shigeo S. and {Haiman}, Zolt{\'a}n and {Perna}, Rosalba and {Bartos}, Imre},
        title = "{Observable Signature of Merging Stellar-mass Black Holes in Active Galactic Nuclei}",
      journal = {\apj},
         year = 2023,
        month = jun,
       volume = {950},
       number = {1},
          eid = {13},
        pages = {13},
          doi = {10.3847/1538-4357/acc4bb},
archivePrefix = {arXiv},
       eprint = {2301.07111},
 primaryClass = {astro-ph.HE},
       adsurl = {https://ui.adsabs.harvard.edu/abs/2023ApJ...950...13T}
}

@ARTICLE{ChenYX232,
       author = {{Chen}, Yi-Xian and {Lin}, Douglas N.~C.},
        title = "{Chaotic gas accretion by black holes embedded in AGN discs as cause of low-spin signatures in gravitational wave events}",
      journal = {\mnras},
         year = 2023,
        month = jun,
       volume = {522},
       number = {1},
        pages = {319-329},
          doi = {10.1093/mnras/stad992},
archivePrefix = {arXiv},
       eprint = {2303.17097},
 primaryClass = {astro-ph.HE},
       adsurl = {https://ui.adsabs.harvard.edu/abs/2023MNRAS.522..319C}
}

@ARTICLE{Kaaz232,
       author = {{Kaaz}, Nicholas and {Murguia-Berthier}, Ariadna and {Chatterjee}, Koushik and {Liska}, Matthew T.~P. and {Tchekhovskoy}, Alexander},
        title = "{Jet Formation in 3D GRMHD Simulations of Bondi-Hoyle-Lyttleton Accretion}",
      journal = {\apj},
         year = 2023,
        month = jun,
       volume = {950},
       number = {1},
          eid = {31},
        pages = {31},
          doi = {10.3847/1538-4357/acc7a1},
archivePrefix = {arXiv},
       eprint = {2201.11753},
 primaryClass = {astro-ph.HE},
       adsurl = {https://ui.adsabs.harvard.edu/abs/2023ApJ...950...31K}
}

@ARTICLE{ChenYX231,
       author = {{Chen}, Yi-Xian and {Jiang}, Yan-Fei and {Goodman}, Jeremy and {Ostriker}, Eve C.},
        title = "{3D Radiation Hydrodynamic Simulations of Gravitational Instability in AGN Accretion Disks: Effects of Radiation Pressure}",
      journal = {\apj},
         year = 2023,
        month = may,
       volume = {948},
       number = {2},
          eid = {120},
        pages = {120},
          doi = {10.3847/1538-4357/acc023},
archivePrefix = {arXiv},
       eprint = {2302.10868},
 primaryClass = {astro-ph.HE},
       adsurl = {https://ui.adsabs.harvard.edu/abs/2023ApJ...948..120C}
}

@ARTICLE{ChenK23,
       author = {{Chen}, Ken and {Ren}, Jia and {Dai}, Zi-Gao},
        title = "{The Role of Outflow Feedback on Accretion of Compact Objects in Accretion Disk of Active Galactic Nuclei}",
      journal = {\apj},
         year = 2023,
        month = may,
       volume = {948},
       number = {2},
          eid = {136},
        pages = {136},
          doi = {10.3847/1538-4357/acc45f},
archivePrefix = {arXiv},
       eprint = {2303.07639},
 primaryClass = {astro-ph.HE},
       adsurl = {https://ui.adsabs.harvard.edu/abs/2023ApJ...948..136C}
}

@ARTICLE{Kwan23,
       author = {{Kwan}, Tom M. and {Dai}, Lixin and {Tchekhovskoy}, Alexander},
        title = "{The Effects of Gas Angular Momentum on the Formation of Magnetically Arrested Disks and the Launching of Powerful Jets}",
      journal = {\apjl},
         year = 2023,
        month = apr,
       volume = {946},
       number = {2},
          eid = {L42},
        pages = {L42},
          doi = {10.3847/2041-8213/acc334},
archivePrefix = {arXiv},
       eprint = {2211.12726},
 primaryClass = {astro-ph.HE},
       adsurl = {https://ui.adsabs.harvard.edu/abs/2023ApJ...946L..42K}
}

@ARTICLE{Kaaz231,
       author = {{Kaaz}, Nicholas and {Schr{\o}der}, Sophie Lund and {Andrews}, Jeff J. and {Antoni}, Andrea and {Ramirez-Ruiz}, Enrico},
        title = "{The Hydrodynamic Evolution of Binary Black Holes Embedded within the Vertically Stratified Disks of Active Galactic Nuclei}",
      journal = {\apj},
         year = 2023,
        month = feb,
       volume = {944},
       number = {1},
          eid = {44},
        pages = {44},
          doi = {10.3847/1538-4357/aca967},
archivePrefix = {arXiv},
       eprint = {2103.12088},
 primaryClass = {astro-ph.HE},
       adsurl = {https://ui.adsabs.harvard.edu/abs/2023ApJ...944...44K}
}

@ARTICLE{Graham23,
       author = {{Graham}, Matthew J. and {McKernan}, Barry and {Ford}, K.~E. Saavik and {Stern}, Daniel and {Djorgovski}, S.~G. and {Coughlin}, Michael and {Burdge}, Kevin B. and {Bellm}, Eric C. and {Helou}, George and {Mahabal}, Ashish A. and {Masci}, Frank J. and {Purdum}, Josiah and {Rosnet}, Philippe and {Rusholme}, Ben},
        title = "{A Light in the Dark: Searching for Electromagnetic Counterparts to Black Hole-Black Hole Mergers in LIGO/Virgo O3 with the Zwicky Transient Facility}",
      journal = {\apj},
         year = 2023,
        month = jan,
       volume = {942},
       number = {2},
          eid = {99},
        pages = {99},
          doi = {10.3847/1538-4357/aca480},
archivePrefix = {arXiv},
       eprint = {2209.13004},
 primaryClass = {astro-ph.HE},
       adsurl = {https://ui.adsabs.harvard.edu/abs/2023ApJ...942...99G}
}

@ARTICLE{Curd23,
       author = {{Curd}, Brandon and {Narayan}, Ramesh},
        title = "{GRRMHD simulations of MAD accretion discs declining from super-Eddington to sub-Eddington accretion rates}",
      journal = {\mnras},
         year = 2023,
        month = jan,
       volume = {518},
       number = {3},
        pages = {3441-3461},
          doi = {10.1093/mnras/stac3330},
archivePrefix = {arXiv},
       eprint = {2209.12081},
 primaryClass = {astro-ph.HE},
       adsurl = {https://ui.adsabs.harvard.edu/abs/2023MNRAS.518.3441C}
}

@ARTICLE{Eyles-Ferris22,
       author = {{Eyles-Ferris}, R.~A.~J. and {Starling}, R.~L.~C. and {O'Brien}, P.~T. and {Nixon}, C.~J. and {Coughlin}, Eric R.},
        title = "{Simulated optical light curves of super-Eddington tidal disruption events with ZEBRA flows}",
      journal = {\mnras},
         year = 2022,
        month = dec,
       volume = {517},
       number = {4},
        pages = {6013-6021},
          doi = {10.1093/mnras/stac3073},
archivePrefix = {arXiv},
       eprint = {2210.12168},
 primaryClass = {astro-ph.HE},
       adsurl = {https://ui.adsabs.harvard.edu/abs/2022MNRAS.517.6013E}
}

@ARTICLE{Metzger22,
       author = {{Metzger}, Brian D.},
        title = "{Cooling Envelope Model for Tidal Disruption Events}",
      journal = {\apjl},
         year = 2022,
        month = sep,
       volume = {937},
       number = {1},
          eid = {L12},
        pages = {L12},
          doi = {10.3847/2041-8213/ac90ba},
archivePrefix = {arXiv},
       eprint = {2207.07136},
 primaryClass = {astro-ph.HE},
       adsurl = {https://ui.adsabs.harvard.edu/abs/2022ApJ...937L..12M}
}

@ARTICLE{Johnson22,
       author = {{Johnson}, Jarrett Lawrence and {Upton Sanderbeck}, Phoebe R.},
        title = "{A Simple Condition for Sustained Super-Eddington Black Hole Growth}",
      journal = {\apj},
         year = 2022,
        month = jul,
       volume = {934},
       number = {1},
          eid = {58},
        pages = {58},
          doi = {10.3847/1538-4357/ac7b81},
archivePrefix = {arXiv},
       eprint = {2201.11757},
 primaryClass = {astro-ph.GA},
       adsurl = {https://ui.adsabs.harvard.edu/abs/2022ApJ...934...58J}
}

@ARTICLE{Tagawa22,
       author = {{Tagawa}, Hiromichi and {Kimura}, Shigeo S. and {Haiman}, Zolt{\'a}n and {Perna}, Rosalba and {Tanaka}, Hidekazu and {Bartos}, Imre},
        title = "{Can Stellar-mass Black Hole Growth Disrupt Disks of Active Galactic Nuclei? The Role of Mechanical Feedback}",
      journal = {\apj},
         year = 2022,
        month = mar,
       volume = {927},
       number = {1},
          eid = {41},
        pages = {41},
          doi = {10.3847/1538-4357/ac45f8},
archivePrefix = {arXiv},
       eprint = {2112.01544},
 primaryClass = {astro-ph.HE},
       adsurl = {https://ui.adsabs.harvard.edu/abs/2022ApJ...927...41T}
}

@ARTICLE{Pan21,
       author = {{Pan}, Zhen and {Yang}, Huan},
        title = "{Supercritical Accretion of Stellar-mass Compact Objects in Active Galactic Nuclei}",
      journal = {\apj},
         year = 2021,
        month = dec,
       volume = {923},
       number = {2},
          eid = {173},
        pages = {173},
          doi = {10.3847/1538-4357/ac249c},
archivePrefix = {arXiv},
       eprint = {2108.00267},
 primaryClass = {astro-ph.HE},
       adsurl = {https://ui.adsabs.harvard.edu/abs/2021ApJ...923..173P}
}

@ARTICLE{LiYP21,
       author = {{Li}, Ya-Ping and {Dempsey}, Adam M. and {Li}, Shengtai and {Li}, Hui and {Li}, Jiaru},
        title = "{Orbital Evolution of Binary Black Holes in Active Galactic Nucleus Disks: A Disk Channel for Binary Black Hole Mergers?}",
      journal = {\apj},
         year = 2021,
        month = apr,
       volume = {911},
       number = {2},
          eid = {124},
        pages = {124},
          doi = {10.3847/1538-4357/abed48},
archivePrefix = {arXiv},
       eprint = {2101.09406},
 primaryClass = {astro-ph.HE},
       adsurl = {https://ui.adsabs.harvard.edu/abs/2021ApJ...911..124L}
}

@ARTICLE{Wang21,
       author = {{Wang}, Jian-Min and {Liu}, Jun-Rong and {Ho}, Luis C. and {Du}, Pu},
        title = "{Accretion-modified Stars in Accretion Disks of Active Galactic Nuclei: Slowly Transient Appearance}",
      journal = {\apjl},
         year = 2021,
        month = apr,
       volume = {911},
       number = {1},
          eid = {L14},
        pages = {L14},
          doi = {10.3847/2041-8213/abee81},
archivePrefix = {arXiv},
       eprint = {2103.07708},
 primaryClass = {astro-ph.HE},
       adsurl = {https://ui.adsabs.harvard.edu/abs/2021ApJ...911L..14W}
}

@ARTICLE{Kitaki21,
       author = {{Kitaki}, Takaaki and {Mineshige}, Shin and {Ohsuga}, Ken and {Kawashima}, Tomohisa},
        title = "{The origins and impact of outflow from super-Eddington flow}",
      journal = {\pasj},
         year = 2021,
        month = apr,
       volume = {73},
       number = {2},
        pages = {450-466},
          doi = {10.1093/pasj/psab011},
archivePrefix = {arXiv},
       eprint = {2101.11028},
 primaryClass = {astro-ph.HE},
       adsurl = {https://ui.adsabs.harvard.edu/abs/2021PASJ...73..450K}
}

@ARTICLE{Coughlin20,
       author = {{Coughlin}, Eric R. and {Begelman}, Mitchell C.},
        title = "{Structured, relativistic jets driven by radiation}",
      journal = {\mnras},
         year = 2020,
        month = dec,
       volume = {499},
       number = {3},
        pages = {3158-3177},
          doi = {10.1093/mnras/staa3026},
archivePrefix = {arXiv},
       eprint = {2009.03898},
 primaryClass = {astro-ph.HE},
       adsurl = {https://ui.adsabs.harvard.edu/abs/2020MNRAS.499.3158C}
}

@ARTICLE{Fabj20,
       author = {{Fabj}, Gaia and {Nasim}, Syeda S. and {Caban}, Freddy and {Ford}, K.~E. Saavik and {McKernan}, Barry and {Bellovary}, Jillian M.},
        title = "{Aligning Nuclear Cluster Orbits with an Active Galactic Nucleus Accretion Disc}",
      journal = {\mnras},
         year = 2020,
        month = dec,
       volume = {499},
       number = {2},
        pages = {2608-2616},
          doi = {10.1093/mnras/staa3004},
archivePrefix = {arXiv},
       eprint = {2006.11229},
 primaryClass = {astro-ph.GA},
       adsurl = {https://ui.adsabs.harvard.edu/abs/2020MNRAS.499.2608F}
}

@ARTICLE{Tagawa20,
       author = {{Tagawa}, Hiromichi and {Haiman}, Zolt{\'a}n and {Kocsis}, Bence},
        title = "{Formation and Evolution of Compact-object Binaries in AGN Disks}",
      journal = {\apj},
         year = 2020,
        month = jul,
       volume = {898},
       number = {1},
          eid = {25},
        pages = {25},
          doi = {10.3847/1538-4357/ab9b8c},
archivePrefix = {arXiv},
       eprint = {1912.08218},
 primaryClass = {astro-ph.GA},
       adsurl = {https://ui.adsabs.harvard.edu/abs/2020ApJ...898...25T}
}

@ARTICLE{Graham20,
       author = {{Graham}, M.~J. and {Ford}, K.~E.~S. and {McKernan}, B. and {Ross}, N.~P. and {Stern}, D. and {Burdge}, K. and {Coughlin}, M. and {Djorgovski}, S.~G. and {Drake}, A.~J. and {Duev}, D. and {Kasliwal}, M. and {Mahabal}, A.~A. and {van Velzen}, S. and {Belecki}, J. and {Bellm}, E.~C. and {Burruss}, R. and {Cenko}, S.~B. and {Cunningham}, V. and {Helou}, G. and {Kulkarni}, S.~R. and {Masci}, F.~J. and {Prince}, T. and {Reiley}, D. and {Rodriguez}, H. and {Rusholme}, B. and {Smith}, R.~M. and {Soumagnac}, M.~T.},
        title = "{Candidate Electromagnetic Counterpart to the Binary Black Hole Merger Gravitational-Wave Event S190521g$^{*}$}",
      journal = {\prl},
         year = 2020,
        month = jun,
       volume = {124},
       number = {25},
          eid = {251102},
        pages = {251102},
          doi = {10.1103/PhysRevLett.124.251102},
archivePrefix = {arXiv},
       eprint = {2006.14122},
 primaryClass = {astro-ph.HE},
       adsurl = {https://ui.adsabs.harvard.edu/abs/2020PhRvL.124y1102G}
}

@ARTICLE{Ruan20,
       author = {{Ruan}, Wen-Hong and {Guo}, Zong-Kuan and {Cai}, Rong-Gen and {Zhang}, Yuan-Zhong},
        title = "{Taiji program: Gravitational-wave sources}",
      journal = {International Journal of Modern Physics A},
         year = 2020,
        month = jun,
       volume = {35},
       number = {17},
          eid = {2050075},
        pages = {2050075},
          doi = {10.1142/S0217751X2050075X},
archivePrefix = {arXiv},
       eprint = {1807.09495},
 primaryClass = {gr-qc},
       adsurl = {https://ui.adsabs.harvard.edu/abs/2020IJMPA..3550075R}
}

@ARTICLE{Secunda19,
       author = {{Secunda}, Amy and {Bellovary}, Jillian and {Mac Low}, Mordecai-Mark and {Ford}, K.~E. Saavik and {McKernan}, Barry and {Leigh}, Nathan W.~C. and {Lyra}, Wladimir and {S{\'a}ndor}, Zsolt},
        title = "{Orbital Migration of Interacting Stellar Mass Black Holes in Disks around Supermassive Black Holes}",
      journal = {\apj},
         year = 2019,
        month = jun,
       volume = {878},
       number = {2},
          eid = {85},
        pages = {85},
          doi = {10.3847/1538-4357/ab20ca},
archivePrefix = {arXiv},
       eprint = {1807.02859},
 primaryClass = {astro-ph.HE},
       adsurl = {https://ui.adsabs.harvard.edu/abs/2019ApJ...878...85S}
}

@ARTICLE{Kanagawa18,
       author = {{Kanagawa}, Kazuhiro D. and {Tanaka}, Hidekazu and {Szuszkiewicz}, Ewa},
        title = "{Radial Migration of Gap-opening Planets in Protoplanetary Disks. I. The Case of a Single Planet}",
      journal = {\apj},
         year = 2018,
        month = jul,
       volume = {861},
       number = {2},
          eid = {140},
        pages = {140},
          doi = {10.3847/1538-4357/aac8d9},
archivePrefix = {arXiv},
       eprint = {1805.11101},
 primaryClass = {astro-ph.EP},
       adsurl = {https://ui.adsabs.harvard.edu/abs/2018ApJ...861..140K}
}

@ARTICLE{Jimenez17,
       author = {{Jim{\'e}nez}, Mar{\'\i}a Alejandra and {Masset}, Fr{\'e}d{\'e}ric S.},
        title = "{Improved torque formula for low- and intermediate-mass planetary migration}",
      journal = {\mnras},
         year = 2017,
        month = nov,
       volume = {471},
       number = {4},
        pages = {4917-4929},
          doi = {10.1093/mnras/stx1946},
archivePrefix = {arXiv},
       eprint = {1707.08988},
 primaryClass = {astro-ph.EP},
       adsurl = {https://ui.adsabs.harvard.edu/abs/2017MNRAS.471.4917J}
}

@ARTICLE{Amaro-Seoane17,
       author = {{Amaro-Seoane}, Pau and {Audley}, Heather and {Babak}, Stanislav and {Baker}, John and {Barausse}, Enrico and {Bender}, Peter and {Berti}, Emanuele and {Binetruy}, Pierre and {Born}, Michael and {Bortoluzzi}, Daniele and {Camp}, Jordan and {Caprini}, Chiara and {Cardoso}, Vitor and {Colpi}, Monica and {Conklin}, John and {Cornish}, Neil and {Cutler}, Curt and {Danzmann}, Karsten and {Dolesi}, Rita and {Ferraioli}, Luigi and {Ferroni}, Valerio and {Fitzsimons}, Ewan and {Gair}, Jonathan and {Gesa Bote}, Lluis and {Giardini}, Domenico and {Gibert}, Ferran and {Grimani}, Catia and {Halloin}, Hubert and {Heinzel}, Gerhard and {Hertog}, Thomas and {Hewitson}, Martin and {Holley-Bockelmann}, Kelly and {Hollington}, Daniel and {Hueller}, Mauro and {Inchauspe}, Henri and {Jetzer}, Philippe and {Karnesis}, Nikos and {Killow}, Christian and {Klein}, Antoine and {Klipstein}, Bill and {Korsakova}, Natalia and {Larson}, Shane L and {Livas}, Jeffrey and {Lloro}, Ivan and {Man}, Nary and {Mance}, Davor and {Martino}, Joseph and {Mateos}, Ignacio and {McKenzie}, Kirk and {McWilliams}, Sean T and {Miller}, Cole and {Mueller}, Guido and {Nardini}, Germano and {Nelemans}, Gijs and {Nofrarias}, Miquel and {Petiteau}, Antoine and {Pivato}, Paolo and {Plagnol}, Eric and {Porter}, Ed and {Reiche}, Jens and {Robertson}, David and {Robertson}, Norna and {Rossi}, Elena and {Russano}, Giuliana and {Schutz}, Bernard and {Sesana}, Alberto and {Shoemaker}, David and {Slutsky}, Jacob and {Sopuerta}, Carlos F. and {Sumner}, Tim and {Tamanini}, Nicola and {Thorpe}, Ira and {Troebs}, Michael and {Vallisneri}, Michele and {Vecchio}, Alberto and {Vetrugno}, Daniele and {Vitale}, Stefano and {Volonteri}, Marta and {Wanner}, Gudrun and {Ward}, Harry and {Wass}, Peter and {Weber}, William and {Ziemer}, John and {Zweifel}, Peter},
        title = "{Laser Interferometer Space Antenna}",
      journal = {arXiv e-prints},
         year = 2017,
        month = feb,
          eid = {arXiv:1702.00786},
        pages = {arXiv:1702.00786},
          doi = {10.48550/arXiv.1702.00786},
archivePrefix = {arXiv},
       eprint = {1702.00786},
 primaryClass = {astro-ph.IM},
       adsurl = {https://ui.adsabs.harvard.edu/abs/2017arXiv170200786A}
}

@ARTICLE{Begelman17,
       author = {{Begelman}, Mitchell C. and {Volonteri}, Marta},
        title = "{Hyperaccreting black holes in galactic nuclei}",
      journal = {\mnras},
         year = 2017,
        month = jan,
       volume = {464},
       number = {1},
        pages = {1102-1107},
          doi = {10.1093/mnras/stw2446},
archivePrefix = {arXiv},
       eprint = {1609.07137},
 primaryClass = {astro-ph.HE},
       adsurl = {https://ui.adsabs.harvard.edu/abs/2017MNRAS.464.1102B}
}

@ARTICLE{Kratter16,
       author = {{Kratter}, Kaitlin and {Lodato}, Giuseppe},
        title = "{Gravitational Instabilities in Circumstellar Disks}",
      journal = {\araa},
         year = 2016,
        month = sep,
       volume = {54},
        pages = {271-311},
          doi = {10.1146/annurev-astro-081915-023307},
archivePrefix = {arXiv},
       eprint = {1603.01280},
 primaryClass = {astro-ph.SR},
       adsurl = {https://ui.adsabs.harvard.edu/abs/2016ARA&A..54..271K}
}

@ARTICLE{Inayoshi16,
       author = {{Inayoshi}, Kohei and {Haiman}, Zolt{\'a}n and {Ostriker}, Jeremiah P.},
        title = "{Hyper-Eddington accretion flows on to massive black holes}",
      journal = {\mnras},
         year = 2016,
        month = jul,
       volume = {459},
       number = {4},
        pages = {3738-3755},
          doi = {10.1093/mnras/stw836},
archivePrefix = {arXiv},
       eprint = {1511.02116},
 primaryClass = {astro-ph.HE},
       adsurl = {https://ui.adsabs.harvard.edu/abs/2016MNRAS.459.3738I}
}

@ARTICLE{Luo16,
       author = {{Luo}, Jun and {Chen}, Li-Sheng and {Duan}, Hui-Zong and {Gong}, Yun-Gui and {Hu}, Shoucun and {Ji}, Jianghui and {Liu}, Qi and {Mei}, Jianwei and {Milyukov}, Vadim and {Sazhin}, Mikhail and {Shao}, Cheng-Gang and {Toth}, Viktor T. and {Tu}, Hai-Bo and {Wang}, Yamin and {Wang}, Yan and {Yeh}, Hsien-Chi and {Zhan}, Ming-Sheng and {Zhang}, Yonghe and {Zharov}, Vladimir and {Zhou}, Ze-Bing},
        title = "{TianQin: a space-borne gravitational wave detector}",
      journal = {Classical and Quantum Gravity},
         year = 2016,
        month = feb,
       volume = {33},
       number = {3},
          eid = {035010},
        pages = {035010},
          doi = {10.1088/0264-9381/33/3/035010},
archivePrefix = {arXiv},
       eprint = {1512.02076},
 primaryClass = {astro-ph.IM},
       adsurl = {https://ui.adsabs.harvard.edu/abs/2016CQGra..33c5010L}
}

@ARTICLE{Sadowski15,
       author = {{Sadowski}, Aleksander and {Narayan}, Ramesh},
        title = "{Powerful radiative jets in supercritical accretion discs around non-spinning black holes}",
      journal = {\mnras},
         year = 2015,
        month = nov,
       volume = {453},
       number = {3},
        pages = {3213-3221},
          doi = {10.1093/mnras/stv1802},
archivePrefix = {arXiv},
       eprint = {1503.00654},
 primaryClass = {astro-ph.HE},
       adsurl = {https://ui.adsabs.harvard.edu/abs/2015MNRAS.453.3213S}
}

@ARTICLE{McKernan14,
       author = {{McKernan}, B. and {Ford}, K.~E.~S. and {Kocsis}, B. and {Lyra}, W. and {Winter}, L.~M.},
        title = "{Intermediate-mass black holes in AGN discs - II. Model predictions and observational constraints}",
      journal = {\mnras},
         year = 2014,
        month = jun,
       volume = {441},
       number = {1},
        pages = {900-909},
          doi = {10.1093/mnras/stu553},
archivePrefix = {arXiv},
       eprint = {1403.6433},
 primaryClass = {astro-ph.GA},
       adsurl = {https://ui.adsabs.harvard.edu/abs/2014MNRAS.441..900M}
}

@ARTICLE{Coughlin14,
       author = {{Coughlin}, Eric R. and {Begelman}, Mitchell C.},
        title = "{Hyperaccretion during Tidal Disruption Events: Weakly Bound Debris Envelopes and Jets}",
      journal = {\apj},
         year = 2014,
        month = feb,
       volume = {781},
       number = {2},
          eid = {82},
        pages = {82},
          doi = {10.1088/0004-637X/781/2/82},
archivePrefix = {arXiv},
       eprint = {1312.5314},
 primaryClass = {astro-ph.HE},
       adsurl = {https://ui.adsabs.harvard.edu/abs/2014ApJ...781...82C}
}

@BOOK{Netzer13,
       author = {{Netzer}, Hagai},
        title = "{The Physics and Evolution of Active Galactic Nuclei}",
         year = 2013,
         publisher = {Cambridge, UK: Cambridge University Press},
       adsurl = {https://ui.adsabs.harvard.edu/abs/2013peag.book.....N}
}

@ARTICLE{Gultekin12,
       author = {{G{\"u}ltekin}, Kayhan and {Miller}, Jon M.},
        title = "{Observable Consequences of Merger-driven Gaps and Holes in Black Hole Accretion Disks}",
      journal = {\apj},
         year = 2012,
        month = dec,
       volume = {761},
       number = {2},
          eid = {90},
        pages = {90},
          doi = {10.1088/0004-637X/761/2/90},
archivePrefix = {arXiv},
       eprint = {1207.0296},
 primaryClass = {astro-ph.HE},
       adsurl = {https://ui.adsabs.harvard.edu/abs/2012ApJ...761...90G}
}

@ARTICLE{McKernan12,
       author = {{McKernan}, B. and {Ford}, K.~E.~S. and {Lyra}, W. and {Perets}, H.~B.},
        title = "{Intermediate mass black holes in AGN discs - I. Production and growth}",
      journal = {\mnras},
         year = 2012,
        month = sep,
       volume = {425},
       number = {1},
        pages = {460-469},
          doi = {10.1111/j.1365-2966.2012.21486.x},
archivePrefix = {arXiv},
       eprint = {1206.2309},
 primaryClass = {astro-ph.GA},
       adsurl = {https://ui.adsabs.harvard.edu/abs/2012MNRAS.425..460M}
}

@ARTICLE{Begelman12,
       author = {{Begelman}, Mitchell C.},
        title = "{Radiatively inefficient accretion: breezes, winds and hyperaccretion}",
      journal = {\mnras},
         year = 2012,
        month = mar,
       volume = {420},
       number = {4},
        pages = {2912-2923},
          doi = {10.1111/j.1365-2966.2011.20071.x},
archivePrefix = {arXiv},
       eprint = {1110.5356},
 primaryClass = {astro-ph.HE},
       adsurl = {https://ui.adsabs.harvard.edu/abs/2012MNRAS.420.2912B}
}

@ARTICLE{Kocsis11,
       author = {{Kocsis}, Bence and {Yunes}, Nicol{\'a}s and {Loeb}, Abraham},
        title = "{Observable signatures of extreme mass-ratio inspiral black hole binaries embedded in thin accretion disks}",
      journal = {\prd},
         year = 2011,
        month = jul,
       volume = {84},
       number = {2},
          eid = {024032},
        pages = {024032},
          doi = {10.1103/PhysRevD.84.024032},
archivePrefix = {arXiv},
       eprint = {1104.2322},
 primaryClass = {astro-ph.GA},
       adsurl = {https://ui.adsabs.harvard.edu/abs/2011PhRvD..84b4032K}
}

@BOOK{Kato08,
       author = {{Kato}, S. and {Fukue}, J. and {Mineshige}, S.},
        title = "{Black-Hole Accretion Disks --- Towards a New Paradigm ---}",
         year = 2008,
        publisher = {Kyoto, Japan: Kyoto University Press},
       adsurl = {https://ui.adsabs.harvard.edu/abs/2008bhad.book.....K}
}

@ARTICLE{King06,
       author = {{King}, A.~R. and {Pringle}, J.~E.},
        title = "{Growing supermassive black holes by chaotic accretion}",
      journal = {\mnras},
         year = 2006,
        month = nov,
       volume = {373},
       number = {1},
        pages = {L90-L92},
          doi = {10.1111/j.1745-3933.2006.00249.x},
archivePrefix = {arXiv},
       eprint = {astro-ph/0609598},
 primaryClass = {astro-ph},
       adsurl = {https://ui.adsabs.harvard.edu/abs/2006MNRAS.373L..90K}
}

@ARTICLE{TQM05,
       author = {{Thompson}, Todd A. and {Quataert}, Eliot and {Murray}, Norman},
        title = "{Radiation Pressure-supported Starburst Disks and Active Galactic Nucleus Fueling}",
      journal = {\apj},
         year = 2005,
        month = sep,
       volume = {630},
       number = {1},
        pages = {167-185},
          doi = {10.1086/431923},
archivePrefix = {arXiv},
       eprint = {astro-ph/0503027},
 primaryClass = {astro-ph},
       adsurl = {https://ui.adsabs.harvard.edu/abs/2005ApJ...630..167T}
}

@ARTICLE{Edgar04,
       author = {{Edgar}, Richard},
        title = "{A review of Bondi-Hoyle-Lyttleton accretion}",
      journal = {\nar},
         year = 2004,
        month = sep,
       volume = {48},
       number = {10},
        pages = {843-859},
          doi = {10.1016/j.newar.2004.06.001},
archivePrefix = {arXiv},
       eprint = {astro-ph/0406166},
 primaryClass = {astro-ph},
       adsurl = {https://ui.adsabs.harvard.edu/abs/2004NewAR..48..843E}
}

@ARTICLE{SG03,
       author = {{Sirko}, Edwin and {Goodman}, Jeremy},
        title = "{Spectral energy distributions of marginally self-gravitating quasi-stellar object discs}",
      journal = {\mnras},
         year = 2003,
        month = may,
       volume = {341},
       number = {2},
        pages = {501-508},
          doi = {10.1046/j.1365-8711.2003.06431.x},
archivePrefix = {arXiv},
       eprint = {astro-ph/0209469},
 primaryClass = {astro-ph},
       adsurl = {https://ui.adsabs.harvard.edu/abs/2003MNRAS.341..501S}
}

@ARTICLE{Ward97,
       author = {{Ward}, William R.},
        title = "{Protoplanet Migration by Nebula Tides}",
      journal = {\icarus},
         year = 1997,
        month = apr,
       volume = {126},
       number = {2},
        pages = {261-281},
          doi = {10.1006/icar.1996.5647},
       adsurl = {https://ui.adsabs.harvard.edu/abs/1997Icar..126..261W}
}

@ARTICLE{Begelman79,
       author = {{Begelman}, M.~C.},
        title = "{Can a spherically accreting black hole radiate very near the Eddington limit?}",
      journal = {\mnras},
         year = 1979,
        month = apr,
       volume = {187},
        pages = {237-251},
          doi = {10.1093/mnras/187.2.237},
       adsurl = {https://ui.adsabs.harvard.edu/abs/1979MNRAS.187..237B}
}

@ARTICLE{BZ77,
       author = {{Blandford}, R.~D. and {Znajek}, R.~L.},
        title = "{Electromagnetic extraction of energy from Kerr black holes.}",
      journal = {\mnras},
         year = 1977,
        month = may,
       volume = {179},
        pages = {433-456},
          doi = {10.1093/mnras/179.3.433},
       adsurl = {https://ui.adsabs.harvard.edu/abs/1977MNRAS.179..433B}
}

@ARTICLE{Toomre64,
       author = {{Toomre}, A.},
        title = "{On the gravitational stability of a disk of stars.}",
      journal = {\apj},
         year = 1964,
        month = may,
       volume = {139},
        pages = {1217-1238},
          doi = {10.1086/147861},
       adsurl = {https://ui.adsabs.harvard.edu/abs/1964ApJ...139.1217T}
}

\end{document}